%% file: aa-tautau.tex
\documentclass[12pt,a4]{article}
 \usepackage{amsmath}
 \usepackage{amssymb}
 \usepackage{mathtools} 
 \usepackage{graphicx}
 \usepackage[merge,numbers,compress]{natbib}
 \usepackage[T1]{fontenc}
 \usepackage{booktabs}
 \usepackage{xcolor} 
 \usepackage{xspace}
 \usepackage{dcolumn}
 \usepackage{placeins}
 \usepackage[colorlinks=true,citecolor=blue!50!black,linkcolor=black]{hyperref}
 \usepackage{caption}
 \usepackage
 [subrefformat=parens,position=top,skip=-15pt,margin=15pt,justification=justified,singlelinecheck=false]
 {subcaption}
 \usepackage{multirow}
\usepackage{slashed}
\usepackage[bottom]{footmisc}
\usepackage{comment}
\usepackage{bigints}
\usepackage{hhline}
\usepackage[normalem]{ulem}
\usepackage{bbold}
\usepackage{extarrows}

\allowdisplaybreaks 

\newcommand\redsout{\bgroup\markoverwith
  {\textcolor{red}{\rule[0.5ex]{2pt}{1pt}}}\ULon}

\newcommand{\processmue}{\gamma\gamma \to \tau^+ \tau^- \to e^+ \mu^- \bar{\nu}_\tau \nu_\tau \bar{\nu}_{\mu} \nu_{e}}

\newcommand{\M}{\mathcal{M}}

\input{macros}

\begin{document}

\title{\hfill ~\\[-30mm]
\phantom{h} \hfill\mbox{\small FR-PHENO-2026-016}
\\[1cm]
\vspace{13mm} 
\textbf{The role of the magnetic moment of the $\boldsymbol{\tau}$-lepton in $\boldsymbol{\tau}$-pair production via ultraperipheral Pb--Pb collisions}
}

\date{}
\author{
Stefan Dittmaier\footnote{E-mail:
  \texttt{stefan.dittmaier@physik.uni-freiburg.de}},
José Luis Hernando Ariza\footnote{E-mail: 
  \texttt{jose.luis.hernando@physik.uni-freiburg.de}},
Mathieu Pellen\footnote{E-mail:
  \texttt{mathieu.pellen@physik.uni-freiburg.de}}
\\[9mm]
{\small\it Universit\"at Freiburg, Physikalisches Institut,} \\
{\small\it Hermann-Herder-Str.\ 3, 79104 Freiburg, Germany}\\[3mm]
}
\maketitle

\begin{abstract}
\noindent
At the LHC, experimental constraints on the anomalous magnetic moment of the $\tau$-lepton, $a_\tau$, are obtained from analyses of ultraperipheral collisions of lead ions. 
Due to the specific kinematic configuration of the process and the fact that the anomalous contribution also arises in higher-order corrections within the Standard Model, care has to be taken when interpreting $a_\tau$ from data.
In that respect, the present work aims at a deeper theoretical understanding of the determination of $a_\tau$ from this process.
To this end, we construct an approximation for the next-to-leading-order QED corrections that identifies the imprint of the anomalous magnetic moment.
To quantify the impact of $a_\tau$ on the next-to-leading-order QED corrections, we perform a numerical comparison between the approximate and the full next-to-leading-order corrections.
Numerical results are presented for inclusive on-shell $\tau$-pair production as well as for a realistic setup in which the $\tau$-leptons decay leptonically.
\end{abstract}

\thispagestyle{empty}

\newpage
\setcounter{page}{1}

\tableofcontents

\section{Introduction}

The experimental determination of the anomalous magnetic moment of the $\tau$-lepton, $a_\tau$, could be utilized to test the Standard Model of Particle Physics (SM) or to set constraints on new physics beyond the Standard Model (BSM).
Given that $a_\tau$ arises at higher perturbative orders, its determination requires a high experimental precision.
However, the short lifetime of $\tau$-leptons, $\tau_{\tau} = 2.9\EXP{-13} \text{ s}$~\cite{ParticleDataGroup:2024cfk}, makes the experimental determination of $a_\tau$ a major challenge.
At the moment, the most accurate determination of $a_\tau$ has been obtained from proton--proton collisions by the CMS Collaboration~\cite{CMS:2024qjo},
\begin{align}\label{eq:CMS_pp_limits}
  -0.0042 < a_{\tau} < 0.0062,  \qquad 95\%\text{ CL}.
\end{align}
Nevertheless, this accuracy is not yet sufficient to test the so-called Schwinger term in QED, 
\begin{align} \label{eq:Schwinger}
  a_{\tau}^{(0)} = \frac{\alpha}{2\pi} = 0.00116\ldots,
\end{align}
which corresponds to the leading-order (LO) contribution to the SM prediction for $a_\tau$~\cite{Keshavarzi:2019abf}, 
\begin{align} 
  a^{\text{SM}}_{\tau} = (117717.1 \pm 3.9)\times10^{-8}.
\end{align}

\begin{figure}
  \centering{
  \hspace{1cm}    
  \raisebox{1pt}{\includegraphics[width=0.35\textwidth]{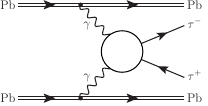}}
  \hspace{2cm}    
  \raisebox{0pt}{\includegraphics[width=0.3\textwidth]{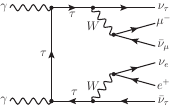}}
  \hfill
  \newline
  \vspace{0.01cm}
  \hspace{4.2cm}  (a) \hspace{6.75cm}  (b) \hfill
  }
  \caption{
  (a) Schematic diagram of $\tau$-pair production induced by the UPC of two lead ions.
  The blob stands for the hard-process interaction.
  (b) Leading-order Feynman diagram for $\processmue$ in the $t$-channel.
  }
  \label{fig:UPC}
\end{figure}

One promising alternative approach to experimentally determine $a_\tau$ is based on ultraperipheral collisions (UPCs) of lead ions at the LHC~\cite{Jofrehei:2022bwh,CMS:2022arf,ATLAS:2022ryk,ATLAS:2026wrz,CMS:2026kdc}.
In these collisions, two lead ions interact elastically at a distance larger than twice their radii.
In this case, photon--photon scattering is the dominant interaction mechanism and $\tau$-lepton pairs can be produced in this way, see Fig.~\ref{fig:UPC}~(a).
This process features two $\gamma\bar{\tau}\tau$ vertices in each of the two tree-level diagrams, which allows for the experimental determination of $a_\tau$.
Such collisions have the advantage that they feature final states with low particle multiplicity and almost background-free signatures.
Moreover, due to the high photon flux induced by the lead ions, the transition rates in UPCs of lead ions are enhanced by a $Z_\mr{Pb}^4$ factor compared to elastic proton--proton collisions or to elastic electron--positron collisions, where $Z_\mr{Pb}$ is the atomic number of lead ($Z_\mr{Pb} = 82$).
Currently, the best experimental constraints on $a_\tau$ obtained from Pb--Pb UPCs are~\cite{ATLAS:2022ryk},
\begin{align}\label{eq:ATLAS_PbPb_limits}
  -0.057 < a_{\tau} < 0.024,  \qquad 95\%\text{ CL}.
\end{align}
In terms of accuracy, these bounds are competitive with the ones obtained at LEP via elastic electron--positron collisions~\cite{DELPHI:2003nah}, but they are still one order of magnitude below the CMS proton--proton results~\cite{CMS:2024qjo}, see Eq.~(\ref{eq:CMS_pp_limits}).
Similar proposals based on photon-induced processes can be found in the literature for future colliders, see \eg Refs.~\cite{Shao:2025xwp,Buttazzo:2026amk,Buttazzo:2026jfu}.
Another strategy to determine $a_\tau$ uses $\tau$-pair production via electron--positron annihilation at Belle II~\cite{Bodrov:2024wrw}.
The sensitivity of these processes to $a_\tau$ has been extensively studied in the literature~\cite{Dyndal:2020yen,Klusek-Gawenda:2022axw,Hoferichter:2025ijh,Gogniat:2025eom,Gogniat:2026zvf,Buttazzo:2026ulg,Senol:2026yjo}.
For a detailed review on the experimental strategies to determine $a_\tau$, see Ref.~\cite{Vignaroli:2026gmq} and references therein.
On the theory side, some effort has been made in the development of automated tools that provide theoretical predictions for UPCs, see Refs.~\cite{Klein:2016yzr,Harland-Lang:2020veo,Burmasov:2021phy,Shao:2022cly,Zhemchugov:2023dfl,Shao:2025bma,Krauss:2026dnq}.
Moreover, dedicated fixed-order calculations have been performed for $\tau$-pair production including next-to-leading-order (NLO) electroweak (EW) corrections, see Refs.~\cite{Jiang:2024dhf,Dittmaier:2025ikh}.

It is important to notice that in the aforementioned experiments the kinematical situation in which the anomalous magnetic moment is defined, \ie for non-relativistic $\tau$-leptons on their mass shell and low-energetic photons, is not fulfilled.
Therefore, special care needs to be taken in the interpretation of the results provided in such analyses.
In the case of $\tau$-pair production via electron--positron annihilation at Belle II, for instance, the intermediate photon has a virtuality of $k^2\approx 100\GeV^2$, which does not satisfy the condition of the photon being low energetic. 
This issue has been already pointed out in Refs.~\cite{Hoferichter:2025zjp,Du:2026yoi}.
In photon-induced processes, the $\tau$-pair is produced via photon--photon scattering so that one of the $\tau$-leptons in the $\gamma\bar{\tau}\tau$ vertices acts as a mediator in a $t$- or a $u$-channel and, therefore, is not on its mass shell.
In the present article, we study the impact of this effect on the determination of $a_\tau$ in $\tau$-pair production induced by Pb--Pb UPCs.
This work builds on the results presented in Ref.~\cite{Dittmaier:2025ikh}, where a detailed theoretical description of the process is provided with special focus on the inclusion of spin correlations between the produced $\tau$-leptons and on NLO EW corrections.
In particular, we discuss the situation of determining $a_\tau$, which appears as higher-order correction in the SM prediction, in experimental analyses, where $a_\tau$ is taken as free parameter in predictions which are typical of lowest order.

The article is structured as follows: In Sec.~\ref{sec:process}, we present the theoretical description of the process and construct an approximation for the NLO QED corrections to $\tau$-pair production via photon--photon scattering.
This approximation makes the imprint of $a_\tau$ in the NLO QED correction explicit.
In Sec.~\ref{sec:results}, we show a numerical comparison between the approximation and the full NLO QED predictions for inclusive $\tau$-pair production via photon--photon scattering (at the partonic level) and via Pb--Pb UPCs. 
Moreover, we show a numerical comparison in a realistic setup for Pb--Pb UPCs, assuming that both $\tau$-leptons decay leptonically. 
The physical interpretation of the numerical results to extract information about $a_\tau$ is discussed in Sec.~\ref{sec:remarks}.  
Final conclusions are provided in Sec.~\ref{sec:conclusion}.

\section{$\boldsymbol{\tau}$-pair production in ultraperipheral heavy-ion collisions}
\label{sec:process}

\subsection{Theoretical description}

In UPCs, the interaction occurs between the electromagnetic radiation emitted by the two ions, and the hard process is induced by photon--photon scattering.
In this work, the hard process is $\tau$-pair production, assuming that both $\tau$-leptons decay leptonically, one into a muon and the other into a positron plus neutrinos, see Fig.~\ref{fig:UPC}~(b),
\begin{align}\label{eq:process}
  \processmue.
\end{align}
%
%
The theoretical framework employed to describe UPCs is the equivalent-photon approximation (EPA)~\cite{vonWeizsacker:1934nji,Williams:1934ad}. 
In this approximation, the cross section $\sigma$ for the UPC of lead ions is computed according to
\begin{align}
  \sigma(\sqrt{s_{\mr{Pb}\mr{Pb}}}) 
  = \int \frac{\rd E_{\gamma_1}}{E_{\gamma_1}} 
         \frac{\rd E_{\gamma_2}}{E_{\gamma_2}} 
         \frac{\rd^2 N^{(\mr{Pb}\mr{Pb})}_{\gamma_1/\mr{Pb}, \gamma_2/\mr{Pb}}}{\rd E_{\gamma_1}\rd E_{\gamma_2}} \,  
         \hat{\sigma}(\sqrt{s_{\gamma\gamma}}),
\end{align}
where $\frac{\rd^2 N^{(\mr{Pb}\mr{Pb})}_{\gamma_1/\mr{Pb}, \gamma_2/\mr{Pb}}}{\rd E_{\gamma_1}\rd E_{\gamma_2}}$ stands for the photon flux and $\hat{\sigma}$ denotes the cross section of the hard process initiated by photons of energies $E_{\gamma_1/\gamma_2}$ collinearly emitted by the lead ions.
Moreover, $\sqrt{s_{\mr{Pb}\mr{Pb}}}$ is the centre-of-mass energy of the Pb--Pb elastic collision, while $\sqrt{s_{\gamma\gamma}}$ is the one of the photon--photon hard process.
To evaluate the photon flux, we use the library \gammaUPC~\cite{Shao:2022cly} and employ the parametrization based on the charge formfactor (ChFF) of the heavy ions~\cite{Vidovic:1992ik}.
The production of a pair of on-shell $\tau$-leptons is the dominant contribution to the final state in~(\ref{eq:process}), 
with spin correlations between the produced $\tau$-leptons significantly affecting the predictions, see Ref.~\cite{Dittmaier:2025ikh} for more details.
This motivates the use of an improved version of the narrow-width approximation (iNWA) to describe the squared matrix element of the hard process, \ie
\begin{align} \label{eq:ME2}
  \overline{| \M |^2} 
  \,\, \underset{\mr{iNWA}}{\longrightarrow} \,\,
  \bigg(\frac{\pi}{m_{\tau}\Gamma_{\tau}}\bigg)^2 \;
  \overline{\Bigg|\sum_{\sigma,\bar{\sigma}}\M_{\text{P},\sigma\bar{\sigma}}\M_{\text{D},\sigma}\M_{\overline{\text{D}},\bar{\sigma}}\Bigg|^2} \, \delta(p_{\tau}^2 - m_{\tau}^2)\delta(\bar{p}_{\tau}^2 - m_{\tau}^2),
\end{align}
where $m_\tau$ and $\Gamma_{\tau}$ denote the mass and the total decay width of the $\tau$-lepton, respectively.
The subscripts P, D, and $\overline{\text{D}}$ refer to on-shell $\tau$-pair production, $\tau^-$-, and $\tau^+$-decay, respectively. 
The $\delta$-functions guarantee that the produced $\tau$-leptons are on-shell, and the sum over the helicities $\sigma$ (for the $\tau^-$) and $\bar{\sigma}$ (for the $\tau^+$) inside the absolute square ensures that the spin information is properly transferred from the production to the decays.
The overline indicates spin summation/average, \ie the squared amplitude is considered for unpolarized external states.

\subsection{QED corrections to $\gamma\gamma\to\tau^+\tau^-$}
\label{sec:form_factor}

\begin{figure}
  \centering{
  \hspace{1cm}
  \raisebox{0pt}{\includegraphics[width=0.35\textwidth]{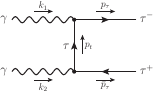}}
  \hspace{1.5cm}
  \raisebox{0pt}{\includegraphics[width=0.35\textwidth]{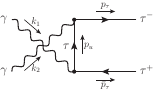}}
  \hfill
  \newline
  \vspace{0.01cm}
  \hspace{3.8cm}  (a) \hspace{6.6cm}  (b) \hfill
  }
  \caption{
  LO Feynman diagrams for $\gamma\gamma\to\tau^+\tau^-$,
  (a) $t$-channel and (b) $u$-channel. 
  }
  \label{fig:aa_to_tautau}
\end{figure}

The full NLO EW correction~\cite{Dittmaier:2025ikh} can be split into three gauge-invariant subsets---$\Delta\hat{\sigma}_\mr{P}$, $\Delta\hat{\sigma}_\mr{D}$, and $\Delta\hat{\sigma}_{\overline{\mr{D}}\,}$---corresponding to corrections to $\tau$-pair production, $\tau^-$-decay, and $\tau^+$-decay, respectively, all based on on-shell $\tau$-leptons.
Moreover, as no $\mr{W}$ bosons are involved in $\gamma\gamma\to\tau^+\tau^-$ at LO, see Fig.~\ref{fig:aa_to_tautau}, 
QED corrections to $\tau$-pair production constitute a gauge-invariant subset of the full NLO EW corrections.
In detail, the NLO EW corrections to the production can be separated in a gauge-invariant way into QED corrections $\Delta\hat{\sigma}_\mr{P}^\mr{QED}$, weak corrections $\Delta\hat{\sigma}_\mr{P}^\mr{weak}$, and corrections from closed fermion loops $\Delta\hat{\sigma}_\mr{P}^\mr{ferm}$.
Since the LO contribution to the anomalous magnetic moment, $a_\tau^{(0)}$, is contained in the NLO QED corrections to the production, we construct an approximation of these corrections with the aim of identifying the imprint of $a_\tau^{(0)}$.
We construct the approximate NLO QED corrections to $\tau$-pair production $\Delta\hat{\sigma}^\mr{appr.}_\mr{QED,P}$ as the sum of two terms.
The anomalous magnetic moment term, $\Delta\hat{\sigma}^{a_\tau}$, isolates the corrections due to $a_\tau^{(0)}$ from the one-loop QED vertex corrections, 
and the Coulomb term, $\Delta\hat{\sigma}^\mr{Coul.}$, accounts for the large photonic corrections due to the Coulomb singularity (Sommerfeld correction) associated with a long-range interaction between the produced $\tau$-leptons, see \eg Refs.~\cite{Dittmaier:1991np,Denner:1995ar}.
The approximate NLO QED corrections to $\tau$-pair production are thus written as 
\begin{align} \label{eq:QED_approx}
  \Delta\hat{\sigma}^\mr{appr.}_\mr{QED,P}  = \Delta\hat{\sigma}^{a_\tau} + \Delta\hat{\sigma}^\mr{Coul.}.
\end{align}
The gauge-invariant corrections to the $\tau$-decays, which are part of the NLO EW correction to the full process, are not affected by the approximation and, therefore,
\begin{align} \label{eq:NLO_approx}
  \Delta\hat{\sigma}^\mr{NLO}_\mr{appr.}
  &= \Delta\hat{\sigma}^\mr{appr.}_\mr{QED,P}
  + \Delta\hat{\sigma}_\mr{D}
  + \Delta\hat{\sigma}_{\overline{\mr{D}}}.
\end{align}
Note that this approximation does not include effects from real radiation occurring in $\tau$-pair production.
Thus, it is not expected to work for observables sensitive to radiation off the produced $\tau$-leptons.
Moreover, since weak corrections and corrections from closed fermion loops to $\tau$-pair production are negligible in the $\alpha(0)$-scheme~\cite{Dittmaier:2025ikh}, these are not included in the approximation.
In the following, we describe the two terms of Eq.~(\ref{eq:QED_approx}) in detail.

\subsubsection{Anomalous magnetic moment as higher-order effect}

\begin{figure}
  \centering{
  \raisebox{0pt}{\includegraphics[width=0.3\textwidth]{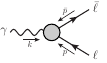}}
  }
  \caption{
  Schematic diagram for the $\gamma\bar{\ell}\ell$ vertex.
  The same conventions as in Ref.~\cite{Denner:2019vbn} are followed throughout for vertex functions, \ie particles and fields are considered as incoming.
  }
  \label{fig:generic_all}
\end{figure}

The anomalous magnetic moment of a lepton $\ell$ arises from loop corrections to the $\gamma\bar{\ell}\ell$ vertex (see Fig.~\ref{fig:generic_all})
in the kinematical situation with two leptons on their mass shell ($p^2=\bar{p}^2=m^2$) and a photon in its on-shell limit ($k^2\to0$).
For on-shell leptons, the photon can only approach its on-shell limit for small momentum $k\to0$.
The ``triple-on-shell limit'', however, can also be reached in other ways, such as $p^2=m^2$, $k^2=0$ with $\bar{p}^2\to m^2$, which is related to the situation in $\gamma\gamma\to\tau^+\tau^-$. 

In the following, we provide a formfactor decomposition for the $\gamma\bar{\ell}\ell$ vertex function $\Gamma_\mu^{\gamma\bar{\ell}\ell}$ for general off-shell kinematics.
Afterwards, we consider the kinematical regime in which $a_\ell$ is defined, establishing the connection between the formfactors and $a_\ell$, as well as other static quantities.
Finally, we identify the kinematical limits in which $a_\tau$ arises as part of the QED vertex corrections to $\gamma\gamma\to\tau^+\tau^-$.

\subsubsection*{General formfactor decomposition of the $\boldsymbol{\gamma\bar{\ell}\ell}$ vertex function}
\label{sec:vertex}

The explicit derivation of the general formfactor decomposition of the vertex function $\Gamma_\mu^{\gamma\bar{\ell}\ell}(k,\bar{p},p)$ is sketched in App.~\ref{app:all_construction}. 
Here, we give the final expression for a well-suited form of the most general $\gamma\bar{\ell}\ell$ vertex function compatible with Lorentz covariance,
\begin{align} \label{eq:all_vertex_function}
  \Gamma_\mu^{\gamma\bar{\ell}\ell}(k,\bar{p},p) = 
  e\bigg[&
  \gamma_\mu \,g_{1}
  + \gamma_\mu\gamma_5 \,g_{2}
  + \frac{\ri\sigma_{\mu\nu}k^\nu}{2m} \,g_{3}
  + \frac{\sigma_{\mu\nu}\gamma_5k^\nu}{2m} \,g_{4} 
  + \frac{\ri k_\mu}{2m}  \,g_{5}
  + \frac{k_\mu}{2m} \gamma_5 \,g_{6} 
  \mhl \notag \\
  &+ \big[\Lambda_+(\bar{p})\gamma_\mu + \gamma_\mu\Lambda_-(p)\big]\,g_{7} 
  + \big[\Lambda_+(\bar{p})\gamma_\mu\gamma_5 + \gamma_\mu\gamma_5\Lambda_-(p)\big]\,g_{8}
  \mhl \notag \\
  &+  \ri\big[\Lambda_+(\bar{p})\gamma_\mu - \gamma_\mu\Lambda_-(p)\big]\,g_{9} 
  + \ri\big[\Lambda_+(\bar{p})\gamma_\mu\gamma_5 - \gamma_\mu\gamma_5\Lambda_-(p)\big]\,g_{10}
  \mhl \notag \\
  &+ \frac{\bar{k}_\mu}{2m}\big[\Lambda_+(\bar{p}) + \Lambda_-(p)\big]\,g_{11}
  + \frac{\ri\bar{k}_\mu}{2m}\big[\Lambda_+(\bar{p})\gamma_5 + \gamma_5\Lambda_-(p)\big]\,g_{12}
  \mhl \notag \\
  &+  \frac{\ri\bar{k}_\mu}{2m}\big[\Lambda_+(\bar{p}) - \Lambda_-(p)\big]\,g_{13}   
  + \frac{\bar{k}_\mu}{2m}\big[\Lambda_+(\bar{p})\gamma_5 - \gamma_5\Lambda_-(p)\big]\,g_{14} 
  \mhl \notag \\
  &+ \frac{\ri k_\mu}{2m}\big[\Lambda_+(\bar{p}) + \Lambda_-(p) \big]\,g_{15}
  + \frac{k_\mu}{2m}\big[\Lambda_+(\bar{p})\gamma_5 + \gamma_5\Lambda_-(p)\big]\,g_{16}  
  \mhl\notag \\
  &+ \frac{k_\mu}{2m}\big[\Lambda_+(\bar{p}) - \Lambda_-(p) \big]\,g_{17}
  + \frac{\ri k_\mu}{2m}\big[\Lambda_+(\bar{p})\gamma_5 - \gamma_5\Lambda_-(p)\big]\,g_{18}  
  \mhl\notag \\
  &+ \Lambda_+(\bar{p})\gamma_\mu\Lambda_-(p) \,g_{19}
  + \Lambda_+(\bar{p})\gamma_\mu\gamma_5\Lambda_-(p) \,g_{20}
  \mhl\notag \\
  &+ \frac{\bar{k}_\mu}{2m}\Lambda_+(\bar{p})\Lambda_-(p) \,g_{21}
  + \frac{\ri \bar{k}_\mu}{2m}\Lambda_+(\bar{p})\gamma_5\Lambda_-(p) \,g_{22}
  \mhl\notag \\
  &+ \frac{\ri k_\mu}{2m}\Lambda_+(\bar{p})\Lambda_-(p) \,g_{23}
   + \frac{k_\mu}{2m}\Lambda_+(\bar{p})\gamma_5\Lambda_-(p) \,g_{24}\bigg]
  \mhl,
\end{align}
where $g_i = g_i(k^2,\bar{p}^2,p^2)$ are dimensionless scalar functions and $\bar{k}^\mu = \bar{p}^\mu - p^\mu$.
Recall that $\bar{p}$ and $p$ denote the momenta of the antilepton $\bar{\ell}$ and of the lepton $\ell$, respectively, and $k^\mu = -(\bar{p}^\mu+p^\mu)$ corresponds to the momentum of the photon.
Note that no assumption on the on-shell conditions of the external legs has been made in Eq.~(\ref{eq:all_vertex_function}).
The operators $\Lambda_\pm$ are defined as
\begin{align} \label{eq:on-shell_operators}
  \Lambda_{\pm}(q) &= \frac{m\pm\slashed{q}}{2m},
\end{align}
\ie they are the usual projectors onto positive/negative-energy solutions of the Dirac equation for the special case of an on-shell momentum $q$ ($q^2=m^2$),
\begin{align} 
  \Lambda_-(q)u(q) &= 0,
  &
  \bar{v}(q)\Lambda_+(q) &=0.
\end{align}

\subsubsection*{Defining kinematics for the anomalous magnetic moment}

As indicated above, the anomalous magnetic moment is defined from the scattering of a non-relativistic lepton in a slowly varying ($k\to 0$) electromagnetic potential, given in Fourier space by $A^\mu_\mr{cl}(k)$. 
This corresponds to the scattering process in which an incoming low-energetic off-shell photon, with momentum $k$, interacts with an incoming on-shell lepton, with momentum $p$, producing an outgoing on-shell lepton, with momentum $p^\prime = -\bar{p}$.
The Dirac spinors $u(p)$ and $u(p^\prime)$ of the respective leptons fulfil the Dirac equations
\begin{align}
  &\Lambda_-(p)u(p) = 0,
  & &\bar{u}(p^\prime) \Lambda_-(p^\prime)
  = \bar{u}(p^\prime) \Lambda_+(\bar{p}) = 0, 
\end{align}
where $p^2 = {p^\prime}^2 = m^2$, with $m$ the mass of the lepton $\ell$.
The amplitude for this interaction is given by $\M = A^\mu_\mr{cl}(k)\M_\mu$, 
where the partial amplitude $\M_\mu$ reads
\begin{align}
  \M_\mu (k = p^\prime - p, p^\prime, p)
  =&\; \bar{u}(p^\prime)
  \Gamma^{\gamma\bar{\ell}\ell}_\mu(k, \bar{p} = -p^\prime, p)u(p)
  \notag \\
  =&\; e\, \bar{u}(p^\prime)\bigg[
  \gamma_\mu \,F_{1}(k^2)
  + \gamma_\mu\gamma_5 \,F_{2}(k^2)
  + \frac{\ri\sigma_{\mu\nu}k^\nu}{2m} \,F_{3}(k^2)
  \notag \\
  &+ \frac{\sigma_{\mu\nu}\gamma_5k^\nu}{2m} \,F_{4}(k^2) 
  + \frac{\ri k_\mu}{2m}  \,F_{5}(k^2)
  + \frac{k_\mu}{2m} \gamma_5 \,F_{6}(k^2) \bigg]u(p),
\end{align}
where $F_i(k^2) = g_i(k^2,m^2,m^2)$ for $i=1,\ldots,6$.
Note that, in the configuration where $\bar{\ell}$ and $\ell$ are on-shell, only the terms in the first line of Eq.~(\ref{eq:all_vertex_function}) lead to non-zero contributions.
Moreover, in this on-shell configuration, the Ward identity $k^\mu\M_\mu=0$, which expresses electromagnetic gauge invariance (see \eg Ref.~\cite{Bohm:2001yx}), yields the constraints
\begin{align}
  &F_2(k^2) + \frac{k^2}{4m^2}F_6(k^2) = 0, 
  &
  &F_5(k^2) = 0.
\end{align} 
Thus,
\begin{align} 
  \M_\mu(k,p^\prime,p)
  =&\; e\, \bar{u}(p^\prime)\bigg[
  \gamma_\mu \, F_1(k^2)
  + \Big(\gamma_\mu - \frac{2m}{k^2}k_\mu\Big)\gamma_5 \,F_2(k^2)
  + \frac{\ri\sigma_{\mu\nu}k^\nu}{2m} \,F_3(k^2)
  \notag \\
  &+ \frac{\sigma_{\mu\nu}\gamma_5k^\nu}{2m}\,F_4(k^2)
  \bigg]u(p),
\end{align}
where $F_1(k^2)$, $F_{2}(k^2)$, $F_{3}(k^2)$, and $F_{4}(k^2)$ are known as {\it charge formfactor}, {\it anapole formfactor}, {\it magnetic dipole formfactor}, and {\it electric dipole formfactor}, respectively (see \eg Ref.~\cite{Jegerlehner:2017gek}). 
These formfactors can be related to static quantities in the limit of low-energetic photons, \ie $k^\mu\to0$.
In this limit, the charge formfactor is fixed by the on-shell renormalization condition of the electric charge to 
\begin{align} \label{eq:on-shell_g_1}
  F_1(0) = g_1(0,m^2,m^2) = 1,
\end{align}
the anapole moment vanishes due to the analyticity of the vertex function, \ie
\begin{align} \label{eq:on-shell_g_2}
  F_2(0) = g_2(0,m^2,m^2) = 0,
\end{align}
and the magnetic and electric dipole formfactors are, respectively, related with the anomalous magnetic moment $a_\ell$ and with the electric dipole moment $d_\ell$ of the lepton via 
\begin{align} \label{eq:on-shell_g_3}
  &F_3(0) = g_3(0,m^2,m^2) = a_\ell, 
  &
  &F_4(0) = g_4(0,m^2,m^2) = - \frac{2m}{e} d_\ell.
\end{align}
At the same time, we emphasize that the off-shell formfactors $F_i(k^2)$, \ie $k^2\neq0$, do not represent measurable quantities and are even gauge dependent.

\subsubsection*{QED vertex corrections to $\boldsymbol{\gamma\gamma\to\tau^+\tau^-}$}
\label{sec:a_l_term}

As shown above, the anomalous magnetic moment of leptons is part of the $\gamma\bar{\ell}\ell$ interaction and relates to the formfactor $g_3(k^2,\bar{p}^2,p^2)$ in the limit $k^\mu\to0$ ($k^2\to0$), $\bar{p}^2\to m^2$, and $p^2\to m^2$, see Eq.~(\ref{eq:on-shell_g_3}).
The LO contribution to $a_\tau$ is given by the Schwinger term, see Eq.~(\ref{eq:Schwinger}).
It arises from the photon exchange between the lepton and the antilepton in the $\gamma\bar{\ell}\ell$ vertex
and is therefore part of the one-loop QED vertex corrections to $\gamma\gamma\to\tau^+\tau^-$.
However, in general, these vertex corrections do not constitute a gauge-independent set on their own as long as the triple-on-shell limit is not reached.
In the following, we isolate the contribution due to $a_\tau$ from the one-loop QED vertex corrections to $\gamma\gamma\to\tau^+\tau^-$ by forcing the magnetic formfactor into the triple-on-shell limit.
This contribution yields the term $\Delta\hat{\sigma}^{a_\tau}$ in Eq.~(\ref{eq:QED_approx}).

One-loop QED vertex contributions to $\gamma\gamma\to\tau^+\tau^-$ can be written as
\begin{align} \label{eq:ME_vertex}
  \M_\mr{vert}^{(\mr{QED},1)} &= \M_{\mr{vert},t}^{(\mr{QED},1)} + \M_{\mr{vert},u}^{(\mr{QED},1)},
\end{align}
where the matrix element $\M_{\mr{vert},u}^{(\mr{QED},1)}$ can be obtained from $\M_{\mr{vert},t}^{(\mr{QED},1)}$ by interchanging the two incoming photons, \ie  
\begin{align} \label{eq:ME_u_vertex}
  \M_{\mr{vert},u}^{(\mr{QED},1)}
  &= \M_{\mr{vert},t}^{(\mr{QED},1)}\Big|_{k_1\leftrightarrow k_2,\,\varepsilon(k_1)\leftrightarrow\varepsilon(k_2)},
\end{align}
and vertex contributions from $t$-channel diagrams $\M_{\mr{vert},t}^{(\mr{QED},1)}$ can be expressed as 
\begin{align} \label{eq:ME_t_vertex}
  \ri\M_{\mr{vert},t}
  &= \bar{u}(p_{\tau})
  \ri\Gamma_\mu^{\gamma\bar{\tau}\tau}(k_1,-p_\tau,p_t)
  \frac{2\ri m_\tau \Lambda_+(p_t)}{t - m_\tau^2}
  \ri\Gamma_\nu^{\gamma\bar{\tau}\tau}(k_2,-p_t,-\bar{p}_\tau)
  v(\bar{p}_\tau)
  \varepsilon^\mu(k_1)\varepsilon^\nu(k_2)
  \notag \\
  &= \sum_{i,j} \ri\M_{\mr{vert},t}^{G_i\tilde{G}_j}
  = \sum_{i,j} \left[ \;
  \raisebox{-24pt}{\includegraphics[width=0.25\textwidth]{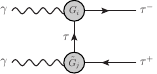}} 
  \right],
\end{align}
where $k_1$ and $k_2$ are the momenta of the incoming photons, $p_{\tau}$ and $\bar{p}_\tau$ are the momenta of the outgoing $\tau^-$- and $\tau^+$-leptons, respectively,
and $t = p_t^2$ is the usual Mandelstam variable with $p_t = p_\tau - k_1$, see Fig.~\ref{fig:aa_to_tautau}~(a).
The gray blobs in the above equation indicate that the vertex has an insertion of the Lorentz structures associated with either the formfactor $G_i(t) = g_i(0,m^2_\tau,t)$ or 
$\tilde{G}_j(t) = g_j(0,t,m^2_\tau)$.
At NLO, only one of the two vertex corrections is included at a time.
Since we are considering only QED corrections, $\Gamma_\mu^{\gamma\bar{\tau}\tau}$ respects the discrete symmetries parity and charge conjugation.
As discussed in App.~\ref{app:trans_prop}, this yields the constraints
\begin{align} \label{eq:QED_constraints}
  g_i(k^2,\bar{p}^2,p^2) &= 0 ,
  &&\mr{for} \; i = 2,4,6,8,10,12,14,16,18,20,22,24,
  \notag \\
  g_i(k^2,\bar{p}^2,p^2) &= g_i(k^2,p^2,\bar{p}^2) ,
  &&\mr{for} \; i = 1,3,7,11,17,19,21,
  \notag \\
  g_i(k^2,\bar{p}^2,p^2) &= -g_i(k^2,p^2,\bar{p}^2) ,
  &&\mr{for} \; i = 5,9,13,15,23.
\end{align}
Additionally, since one of the external $\tau$-leptons in the vertices is on-shell, the contributions of the Lorentz structures associated with $g_{i}$ with $i=19,21,23$ are zero, and, because the external photons are on-shell ($k_i\!\cdot\!\varepsilon(k_i)=0$), the contributions of the Lorentz structures related to $g_{i}$ with $i=5,15,17$ vanish as well.
So far, Eq.~(\ref{eq:ME_t_vertex}) includes all-order corrections to the vertices. 
At the one-loop level, only the $\order{\alpha}$ QED corrections to the formfactors are relevant,
\begin{align} 
   g_{i}(k^2,\bar{p}^2,p^2) 
   = g_{i}^{(0)}(k^2,\bar{p}^2,p^2) 
   + g_{i}^{(1)}(k^2,\bar{p}^2,p^2)
   + \order{\alpha^2},
\end{align}
where, for the formfactors, the superscript $(0)$ and $(1)$ indicate the powers in $\alpha$.
At LO, the $\gamma\bar{\tau}\tau$ vertex function is given by 
${\Gamma_\mu^{\gamma\bar{\tau}\tau}}^{(0)}(k,\bar{p},p) = e\gamma_\mu$ 
and, therefore,
\begin{align}
  &g_1^{(0)}(k^2,\bar{p}^2,p^2) = 1, 
  &
  &g_i^{(0)}(k^2,\bar{p}^2,p^2) = 0, \quad \mr{for} \; i\neq1.
\end{align}
The one-loop QED vertex contributions from $t$-channel diagrams are given by
\begin{align} \label{eq:ME_t_QED_vertex}
  \ri\M^{(\mr{QED},1)}_{\mr{vert},t} 
  =&\;\sum_i\ri{\M^{G_i,(1)}_{\mr{vert},t}}
  \notag \\
  =&\!\!\!\sum_{i=1,3,7,11}\! \left[\,
  \raisebox{-22.5pt}{\includegraphics[width=0.27\textwidth]{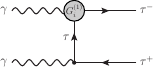}}
  \!\!\!+\!
  \raisebox{-26.5pt}{\includegraphics[width=0.27\textwidth]{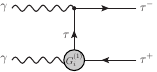}}
  \right]
  \notag \\
  &\!\!\!+\!\sum_{i=9,13} \left[\,
  \raisebox{-22.5pt}{\includegraphics[width=0.27\textwidth]{./Figures/Vertex_t_gig1.pdf}}
  \!\!\!-\!
  \raisebox{-26.5pt}{\includegraphics[width=0.27\textwidth]{./Figures/Vertex_t_g1gi.pdf}}
  \right]\!,
\end{align}
where we have used that Eq.~(\ref{eq:QED_constraints}) implies $\tilde{G}_i(t)\!=\!G_i(t)$ for $i\!=\!1,3,7,11$, and $\tilde{G}_i(t)\!=\!- G_i(t)$ for $i\!=\!9,13$.
The non-zero contributions are
\begin{align}
  \M^{G_1,(1)}_{\mr{vert},t}\!
  =& -16\pi \alpha G_1^{(1)}\!(t)\,m_\tau \,\bar{u}(p_{\tau})\bigg[
  \gamma_\mu
  \frac{\Lambda_+(p_t)}{t - m_\tau^2}
  \gamma_\nu
  \bigg]v(\bar{p}_\tau)
  \varepsilon^\mu(k_1)\varepsilon^\nu(k_2),
  \notag \\
  \M^{G_3,(1)}_{\mr{vert},t}\!
  =&\!-\!8\pi \alpha G_3^{(1)}\!(t)\,m_\tau\,\bar{u}(p_{\tau})\bigg[
  \frac{\ri\sigma_{\mu\alpha}k_1^\alpha}{2m_\tau}
  \frac{\Lambda_+(p_t)}{t - m_\tau^2}
  \gamma_\nu
  \!+\!\gamma_\mu
  \frac{\Lambda_+(p_t)}{t - m_\tau^2}
  \frac{\ri\sigma_{\nu\alpha}k_2^\alpha}{2m_\tau}
  \bigg]v(\bar{p}_\tau)
  \varepsilon^\mu(k_1)\varepsilon^\nu(k_2),
  \notag \\
  \M^{G_7,(1)}_{\mr{vert},t}\!
  =&\;\frac{4\pi\alpha G_7^{(1)}\!(t)}{m_\tau}\,
  \bar{u}(p_{\tau})\slashed{\varepsilon}(k_1)\slashed{\varepsilon}(k_2)v(\bar{p}_\tau),
  \notag \\
  \M^{G_9,(1)}_{\mr{vert},t}\!
  =& - \ri\M^{G_7,(1)}_{\mr{vert},t}\Big|_{G_7\to G_9},
  \notag \\
  \M^{G_{11},(1)}_{\mr{vert},t}\!
  =&-\frac{2\pi\alpha G_{11}^{(1)}\!(t)}{m_\tau^2}\,\bar{u}(p_{\tau})\Big[
  p_{\tau,\mu}\gamma_\nu
  - \gamma_\mu\bar{p}_{\tau,\nu}
  \Big]v(\bar{p}_\tau)\,
  \varepsilon^\mu(k_1)\varepsilon^\nu(k_2),
  \notag \\
  \M^{G_{13},(1)}_{\mr{vert},t}\!
  =& - \ri\M^{G_{11},(1)}_{\mr{vert},t}\Big|_{G_{11}\to G_{13}},
\end{align}
where we have used 
$\Lambda_+(-p_t) = \Lambda_-(p_t)$ 
together with 
$\Lambda_\pm(p_t)\Lambda_\mp(p_t) = \frac{m_\tau^2-t}{4m_\tau^2}$ to simplify 
$\M^{G_{7},(1)}_{\mr{vert},t}$ and $\M^{G_{11},(1)}_{\mr{vert},t}$.
In order to extract the $a_\tau$-contribution, we perform a Taylor expansion of the formfactors around $t\sim m_\tau^2$,
\begin{align}
  G_{i}^{(1)}(t) = G_{i}^{(1)}(m_\tau^2) + \order{t-m_\tau^2}.
\end{align}
After this expansion, the only terms that exhibit the pole structure $(t-m_\tau^2)^{-1}$ are the leading terms in $\M^{G_1,(1)}_{\mr{vert},t}$ and $\M^{G_3,(1)}_{\mr{vert},t}$. 
For the other terms, the pole cancels against the product $\Lambda_\pm(p_t)\Lambda_\mp(p_t)$ or higher-order terms from the Taylor expansion.
Recalling the definition $G_i(x) = g_i(0,x,m_\tau^2)$, the coefficients $G_1^{(1)}(m_\tau^2)$ and $G_3^{(1)}(m_\tau^2)$ can be related to static quantities using Eqs.~(\ref{eq:on-shell_g_1})~and~(\ref{eq:on-shell_g_3}), 
\begin{align}
  &G_{1}^{(1)}(m_\tau^2) = 0, 
  &
  &G_{3}^{(1)}(m_\tau^2) = a_\tau^{(0)} = \frac{\alpha}{2\pi}.
\end{align}
Therefore, the contribution
\begin{align}
  \M^{a_\tau}_{t}\!
  =-8\pi\alpha a_\tau^{(0)} m_\tau  \,\bar{u}(p_{\tau})\bigg[
  \frac{\ri\sigma_{\mu\alpha}k_1^\alpha}{2m_\tau}
  \frac{\Lambda_+(p_t)}{t - m_\tau^2}
  \gamma_\nu
  + \gamma_\mu
  \frac{\Lambda_+(p_t)}{t - m_\tau^2}
  \frac{\ri\sigma_{\nu\alpha}k_2^\alpha}{2m_\tau}
  \bigg]v(\bar{p}_\tau)
  \varepsilon^\mu(k_1)\varepsilon^\nu(k_2),
\end{align}
is the only one containing the pole structure $(t-m_\tau^2)^{-1}$.
Similarly, the contribution
\begin{align}
  \M^{a_\tau}_{u}\!
  = -8\pi \alpha a_\tau^{(0)} m_\tau \,\bar{u}(p_{\tau})\bigg[
  \frac{\ri\sigma_{\mu\alpha}k_2^\alpha}{2m_\tau}
  \frac{\Lambda_+(p_u)}{u - m_\tau^2}
  \gamma_\nu
  + \gamma_\mu
  \frac{\Lambda_+(p_u)}{u - m_\tau^2}
  \frac{\ri\sigma_{\nu\alpha}k_1^\alpha}{2m_\tau}
  \bigg]v(\bar{p}_\tau)
  \varepsilon^\mu(k_2)\varepsilon^\nu(k_1),
\end{align}
is the only one containing the pole structure $(u-m_\tau^2)^{-1}$.
Due to the $t/u$ poles in $\M^{a_\tau}_{t/u}$, the forward/backward-scattering configurations dominate for energies sufficiently above threshold.
The sum of $\M^{a_\tau}_t$ and $\M^{a_\tau}_u$ exhibits the complete contribution induced by $a_\tau$,
\begin{align} \label{eq:ME_a_l}
  \M^{a_\tau} = \M^{a_\tau}_t + \M^{a_\tau}_u.
\end{align} 
Although vertex corrections alone are gauge dependent, $\M^{a_\tau}$ is by definition gauge independent on its own since the formfactors are taken in the triple-on-shell limit.
This yields the first term in Eq.~(\ref{eq:QED_approx}), which is computed as
\begin{align} \label{eq:a_tau_term}
  \Delta\hat{\sigma}^{a_\tau} 
  = \frac{1}{F}\bigg(\frac{\pi}{m_{\tau}\Gamma_{\tau}}\bigg)^2
  \int\rd \Phi_6\, 
  2\Re\big\{\overline{\widetilde{\M}^{(0)^*}_{\mr{iNWA}}
    \widetilde{\M}^{a_\tau}_{\mr{iNWA}}}\big\}
  \, \delta(p_{\tau}^2 - m_{\tau}^2)\delta(\bar{p}_{\tau}^2 - m_{\tau}^2),
\end{align}
where $F=2s_{\gamma\gamma}$ is the flux factor for the initial-state photons and
\begin{align} \label{eq:ME_a_l_iNWA}
  \widetilde{\M}_{\text{iNWA}}^{(0)} 
  &= \sum_{\sigma,\bar{\sigma}}
      \M^{(0)}_{\text{P},\sigma\bar{\sigma}}
      \M^{(0)}_{\text{D},\sigma}
      \M^{(0)}_{\overline{\text{D}},\bar{\sigma}},
  &
  \widetilde{\M}_{\text{iNWA}}^{a_\tau} 
  &= \sum_{\sigma,\bar{\sigma}}
      \M^{a_\tau}_{\sigma\bar{\sigma}}
      \M^{(0)}_{\text{D},\sigma}
      \M^{(0)}_{\overline{\text{D}},\bar{\sigma}}.
\end{align}
The superscript $(0)$ indicates LO matrix elements. 
Moreover, the dependence of the matrix elements on the polarizations of other external states has been suppressed in the notation. 
The analytic expressions for $\M^{a_\tau}_{\bar{\sigma}\sigma}$ in the spinor-helicity formalism can be found in App.~\ref{app:analytical_ME}.

\subsubsection{Coulomb correction at threshold}
\label{sec:Coulomb_term}


The production of a pair of charged particles close to threshold receives large universal corrections associated with the long-range Coulomb interaction between slowly moving produced particles.
This effect is known as Sommerfeld enhancement~\cite{Sommerfeld:1931qaf} and has been extensively discussed in the literature, see \eg Ref.~\cite{Dittmaier:1991np} in the context of W-boson-pair production or Ref.~\cite{Denner:1995ar} in the context of top-pair production.
As indicated in the given references, close to threshold, the universal Coulomb corrections are proportional to the LO cross section.


In the context of NLO QED corrections to $\gamma\gamma\to\tau^+\tau^-$, the Coulomb interaction responsible for the Sommerfeld enhancement arises from the photon exchange between the two produced $\tau$-leptons.
This effect is incorporated into our description of the NLO QED corrections via the approximation,
\begin{align}
    \raisebox{-30pt}{\includegraphics[width=0.27\textwidth]{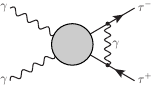}}
    \,\, \asymp{\beta\to 0} \;\;
    \frac{\alpha\pi}{4\beta}g(\beta)\times\!
    \raisebox{-30pt}{\includegraphics[width=0.27\textwidth]{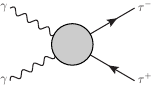}},
\end{align}
where the gray blob stands for any LO production mechanism, $\beta$ denotes the velocity of the produced $\tau$-leptons in the $\tau^+\tau^-$ centre-of-mass frame, and the function $g(\beta)$ is included to guarantee that this effect is significant only near threshold,
\begin{align} \label{eq:beta}
  &g(\beta) = (1-\beta^2)^2,
  &
  &\beta = \sqrt{1 - \frac{4m_\tau^2}{s_{\gamma\gamma}}}.
\end{align}
By construction, far above threshold ($s_{\gamma\gamma} \gg 4m_\tau^2$) the function $g(\beta)$ largely suppresses the contribution,
whereas close to threshold ($s_{\gamma\gamma}\approx 4m_\tau^2$) the function $g(\beta)$ approaches one, thereby reproducing the correct Sommerfeld enhancement.
The Coulomb term in Eq.~(\ref{eq:QED_approx}) is computed as
\begin{align}
  \Delta\hat{\sigma}^\mr{Coul.} 
  = \frac{\alpha\pi}{2\beta}g(\beta) \frac{1}{F}\bigg(\frac{\pi}{m_{\tau}\Gamma_{\tau}}\bigg)^2
  \int\rd \Phi_6\, 
  \overline{\big|\widetilde{\M}^{(0)}_{\mr{iNWA}}\big|^2}
  \, \delta(p_{\tau}^2 - m_{\tau}^2)\delta(\bar{p}_{\tau}^2 - m_{\tau}^2),
\end{align}
where $\widetilde{\M}^{(0)}_{\mr{iNWA}}$ is defined in Eq.~(\ref{eq:ME_a_l_iNWA}).

\section{Numerical results}
\label{sec:results}

\subsection{Input parameters}
\label{sec:inputs}

The numerical results are computed using a mixed input-parameter scheme for the EW coupling, in which the $\alpha(0)$-scheme is employed for $\tau$-pair production and the \GF-scheme for $\tau$-lepton decays, see Ref.~\cite{Dittmaier:2025ikh} for a detailed explanation.
In the $\alpha(0)$-scheme, the electromagnetic coupling is fixed to
\begin{align}
  \alpha^{-1}(0) = 137.035999180, 
\end{align}
while in the \GF-scheme (see, \emph{e.g.}, Ref.~\cite{Denner:2019vbn}), it is fixed according to the relation
\begin{align}
  &\alpha_{\GF} = \frac{\sqrt{2}}{\pi} G_\mu \MW^2 \left( 1 - \frac{\MW^2}{\MZ^2} \right),
  &
  &\mr{with}\;\; \GF = 1.16638\times 10^{-5}\GeV^{-2}\;.
\end{align}
In the \gammaUPC library~\cite{Shao:2022cly}, the value used for the \EW\ coupling is $\alpha^{-1} = 137.036$.
The photon flux is parameterized using the charge formfactor (ChFF) of the heavy ion.
For the particle masses and widths, the following values are used:
\begin{alignat}{2}
  \ME   &= 510.99895\keV,       & \quad \quad \quad \MM         &=    0.1056583755 \GeV,          \nonumber \\
  \ML   &=   1.77686\GeV,       & \quad \quad \quad \Gamma_\tau &=    2.2674\times10^{-12}\GeV,  \nonumber \\
  \Mt   &= 173.0\GeV,           & \quad \quad \quad \Mb         &=    4.92\GeV,                   \nonumber \\
  \Mc   &=   1.51\GeV,          & \quad \quad \quad \MH         &=  125.0\GeV,                    \nonumber \\
  \MZOS &=  91.1876\GeV,        & \quad \quad \quad \GZOS       &=    2.4952\GeV,                 \nonumber \\
  \MWOS &=  80.379\GeV,         & \quad \quad \quad \GWOS       &=    2.085\GeV . 
\end{alignat}
The values of the fermion masses are taken from Ref.~\cite{Beringer:1900zz}. 
The pole masses and widths of the W and Z bosons used in the numerics are obtained from the measured on-shell (OS) values via~\cite{Denner:2019vbn,Bardin:1988xt}
\begin{align}\label{eq:pole-mass-width}
  &M_{V} = \frac{\MVOS}{\sqrt{1+(\GVOS/\MVOS)^2}},
  &
  &\Gamma_{V} = \frac{\GVOS}{\sqrt{1+(\GVOS/\MVOS)^2}},
\end{align}
with $V =\PW, \PZ$.
Finally, since $M_{\text{W}}$ and $M_{\text{Z}}$ are used as independent input parameters, 
the weak mixing angle $\theta_{\text{w}}$ involved in the EW couplings is fixed according to the all-order relation 
\begin{align}
  \text{c}_{\text{w}} \equiv \cos{\theta_{\text{w}}} = \frac{M_{\text{W}}}{M_{\text{Z}}}.
\end{align}

\subsection{Event selection}
\label{sec:selection}

The fiducial phase-space volume is defined following the one of ATLAS for their measurement~\cite{ATLAS:2022ryk} at $\sqrt{s_{\text{PbPb}}} = 5.02 \TeV$.
We require the transverse momentum and the pseudorapidity of the final-state charged leptons ($\ell=\mu,e$) to fulfil the conditions
\begin{align}\label{eq:cuts}
  \ptsub{\ell^\pm} >  4\GeV, \qquad \qquad |\eta_{\ell^\pm}| < 2.5.
\end{align}
Additionally, collinear radiation off the final-state charged leptons is treated via the following photon-recombination procedure: 
Final-state photons are recombined with the final-state charged leptons $\ell$ if
\begin{align}\label{eq:recombination}
  \Delta R_{\gamma\ell} < 0.1.
\end{align}
The angular distance $\Delta R_{ij}$ is defined as,
\begin{align} \label{eq:Delta_R}
  \Delta R_{ij} = \sqrt{(\Delta\phi_{ij})^2 + (\Delta\eta_{ij})^2},
\end{align}
where $\Delta\phi_{ij}$ and $\Delta\eta_{ij}$ are the azimuthal and pseudorapidity differences between the $i$-th and $j$-th particles, 
\begin{align} \label{eq:Delta_phi}
  \Delta\phi_{i j} &= \text{min}\{|\phi_i-\phi_j|, 2\pi-|\phi_i - \phi_j|\},
  &
  \Delta\eta_{i j} &=\eta_i - \eta_j,
\end{align}
respectively.
If condition~(\ref{eq:recombination}) is fulfilled for the two final-state charged leptons, the photon is recombined with the lepton for which the value of $\Delta R_{\gamma\ell}$ is the smallest.
The recombined lepton--photon system is called \textit{dressed lepton} and carries the momentum
\begin{align}
  p_{\ell\gamma} = p_{\ell} + p_{\gamma},
\end{align}
where $p_\ell$ and $p_\gamma$ represent the momenta carried by the corresponding final-state charged lepton and the photon, respectively.

\subsection{Approximate NLO QED corrections to inclusive on-shell $\tau$-pair production}
\label{sec:NLO_QED}


In this section, we discuss in detail the relevance of each term in the approximation~(\ref{eq:QED_approx}).
We study NLO QED corrections to inclusive $\tau$-pair production, \ie with neither $\tau$-decays nor cuts,
first at the partonic level for fixed photon--photon energies, and then for Pb--Pb UPCs. 
Numerical results are provided for the inclusive cross section $\sigma_{\tau\tau}$ and the absolute value of the pseudorapidity of the $\tau^-$-lepton $|\eta_\tau|$.
The different NLO contributions $\Delta\sigma^\NLO$ are given relative to the LO prediction, \ie as relative correction
\begin{align}
  \delta = \frac{\Delta\sigma^\NLO}{\sigma^\LO}.
\end{align}
Note that, since the approximation~(\ref{eq:QED_approx}) does not include effects from real radiation, it is not reasonable to compare it with the NLO QED correction for observables that are sensitive to photon radiation off the $\tau$-leptons. 
This is, for instance, the case for the transverse momentum of the $\tau$-leptons, which is particularly sensitive to collinear radiation.

\subsubsection{Partonic photon--photon collisions}
\label{sec:fixed_cme}

Predictions for the inclusive partonic cross section for $\gamma\gamma\to\tau^+\tau^-$ at fixed photon--photon energies are provided in Table~\ref{tbl:prd_cme}.
\begin{table}
  \centering{
  \begin{tabular}{c||c|c|c|c|c|c}
  \Hl $\sqrt{s_{\gamma\gamma}}\;[\mr{GeV}]$     & $3.8$      & $5$        & $8$        & $10$       & $12$       & $18$        \\
  \hline \hline
  \Hl $\hat{\sigma}^\LO_{\tau\tau}\,[\mr{nb}]$  & $7.955(1)$ & $14.07(1)$ & $9.551(1)$ & $7.132(1)$ & $5.523(1)$ & $3.031(1)$  \\
  \hline\hline
  \Hl $\delta^{a_\tau}\,[\%]$                   & $0.390(1)$ & $0.301(1)$ & $0.287(1)$ & $0.288(1)$ & $0.287(1)$ & $0.284(1)$  \\
  \hline
  \Hl $\delta^{\mr{Coul.}}\,[\%]$               & $2.476(1)$ & $0.416(1)$ & $0.050(1)$ & $0.020(1)$ & $0.009(1)$ & $0.002(1)$  \\
  \hline
  \Hl $\delta^\mr{appr.}_\mr{QED}\,[\%]$        & $2.866(1)$ & $0.717(1)$ & $0.337(1)$ & $0.307(1)$ & $0.296(1)$ & $0.286(1)$  \\
  \hline\hline
  \Hl $\delta^{\mr{QED}}\,[\%]$                 & $2.685(1)$ & $0.793(1)$ & $0.359(1)$ & $0.386(1)$ & $0.456(1)$ & $0.700(1)$  \\
  \end{tabular}
  }
  \caption{
  Inclusive partonic cross section for $\gamma\gamma\to\tau^+\tau^-$ for different fixed photon--photon centre-of-mass energies $\sqrt{s_{\gamma\gamma}}$, which are indicated in the first row. 
  The second row gives the LO cross section.
  The third and fourth rows correspond to the relative corrections from the anomalous magnetic moment and from the Coulomb term, respectively.
  The fifth row gives the approximate QED relative correction.
  The last row provides the full QED relative correction.
  The numbers in brackets indicate the integration errors.
  }
  \label{tbl:prd_cme}
\end{table}
Close to threshold ($2 m_\tau \sim 3.6\GeV$), the main contribution to the approximate QED correction comes from the Coulomb term. 
As the partonic centre-of-mass energy increases, this contribution gets suppressed relative to the $a_\tau$-contribution.
For low partonic centre-of-mass energies, the approximation~(\ref{eq:QED_approx}) is in good agreement with the QED correction.
More concretely, for $\sqrt{s_{\gamma\gamma}} \lesssim 10\,\GeV$, the approximation and the relative QED correction differ by less than $0.1\,\%$ (percent points).
However, for larger partonic centre-of-mass energies, the difference between the relative corrections increases, reaching a $0.4\,\%$ discrepancy for $\sqrt{s_{\gamma\gamma}} = 18\,\GeV$.

\begin{figure}
    \centering{
    \raisebox{0pt}{\includegraphics[width=0.5\columnwidth, height=0.4\columnwidth]{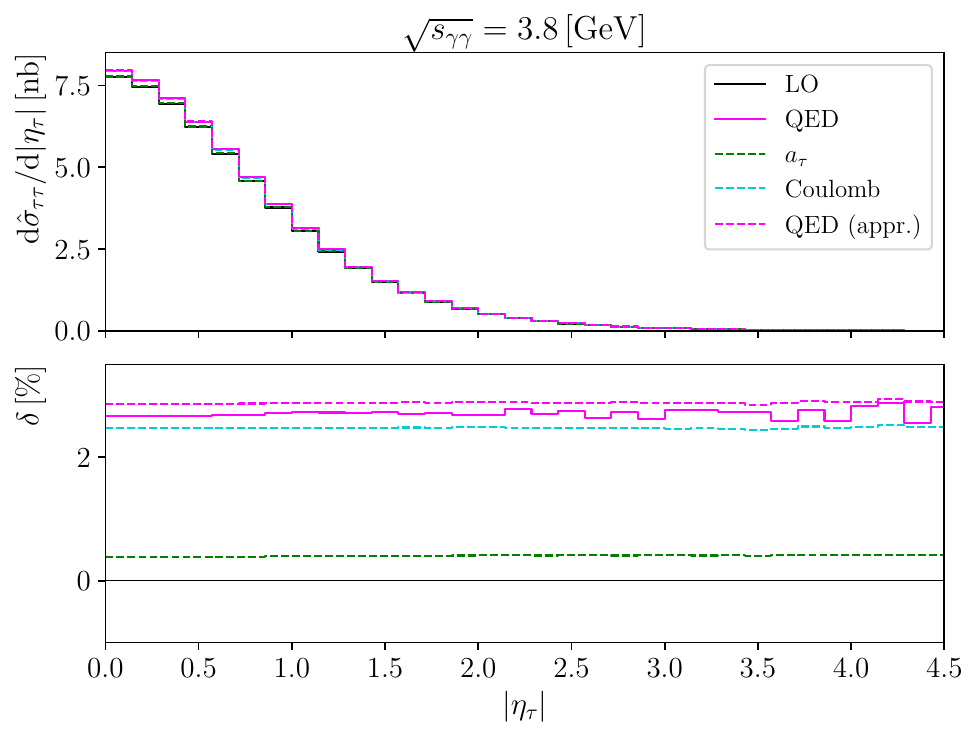}}
    \hspace{-0.3cm}
    \raisebox{0pt}{\includegraphics[width=0.5\columnwidth, height=0.4\columnwidth]{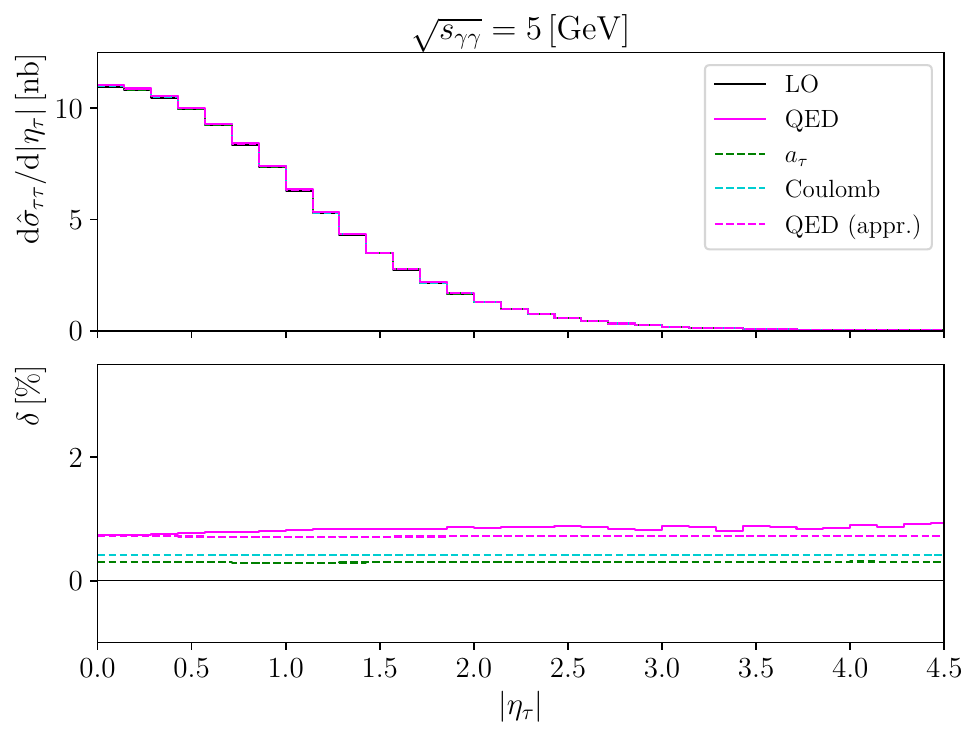}}
    \vspace{-0.7cm}
    \newline
    \vspace{0.01cm}
    \hspace{2.1cm} (a) \hspace{7.15cm} (b) \hfill  
    \newline   
    \raisebox{0pt}{\includegraphics[width=0.5\columnwidth, height=0.4\columnwidth]{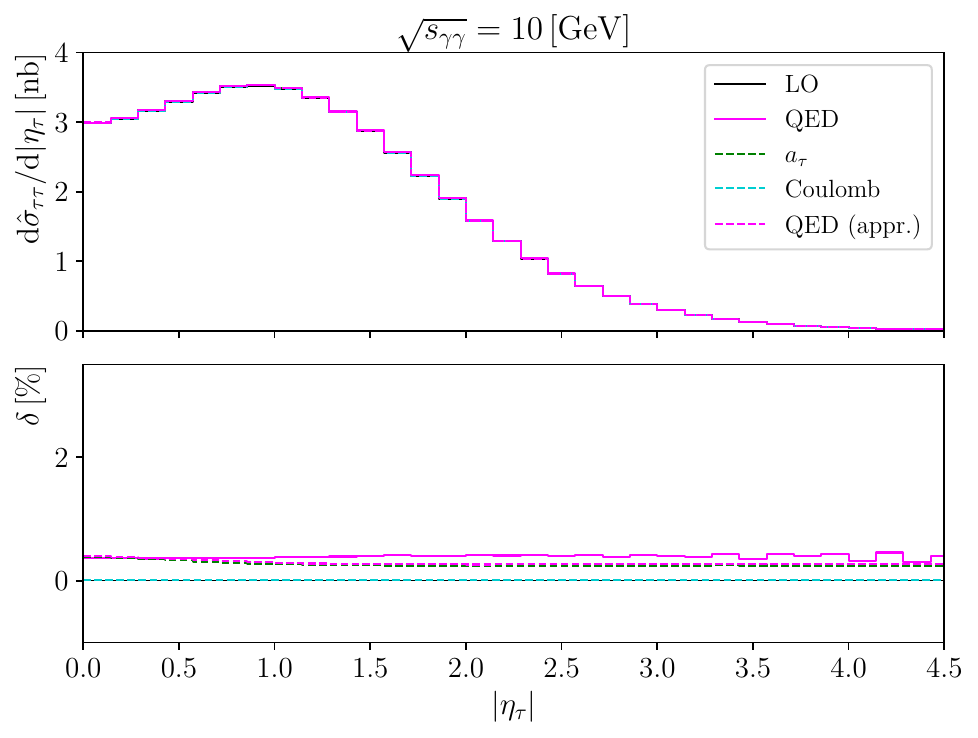}}
    \hspace{-0.3cm}
    \raisebox{0pt}{\includegraphics[width=0.5\columnwidth, height=0.4\columnwidth]{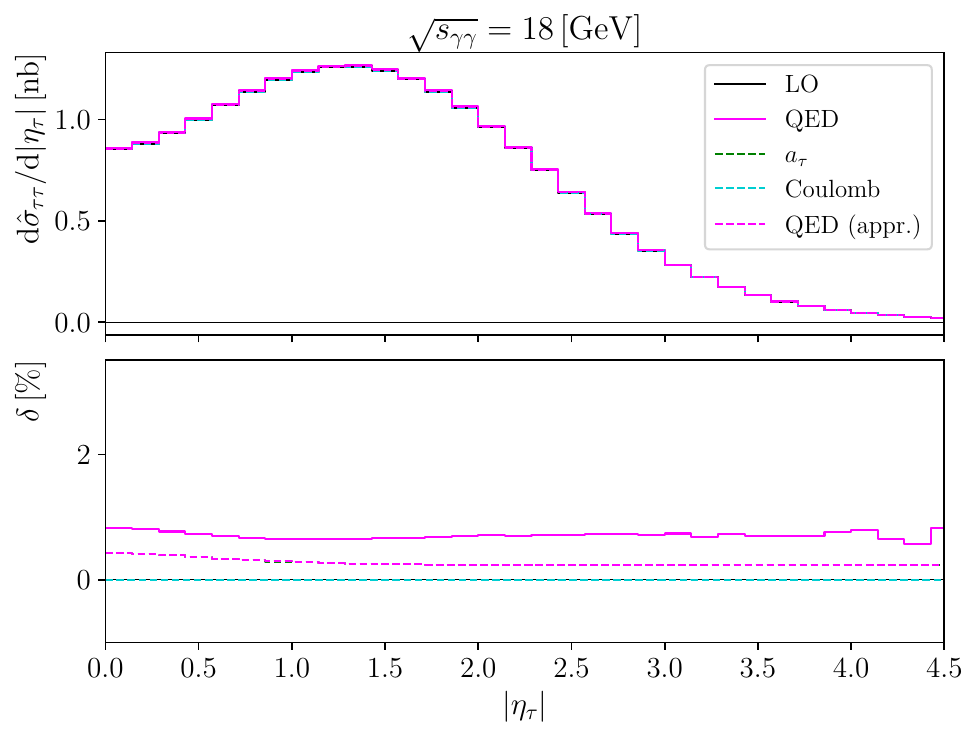}}
    \vspace{-0.7cm}
    \newline
    \vspace{0.01cm}
    \hspace{3.7cm} (c) \hspace{7.25cm} (d) \hfill 
    \vspace{-0.2cm} 
    }
    \caption{
    Differential distribution in |$\eta_\tau$| for $\gamma\gamma\to\tau^+\tau^-$ at fixed partonic photon--photon centre-of-mass energies:
    (a) $3.8\GeV$, 
    (b) $5\GeV$, 
    (c) $10\GeV$, 
    and (d) $18\GeV$.
    The different curves show predictions at LO (solid black),
    including the exact NLO QED correction (solid pink),
    including the $a_\tau$-term (dashed green),
    including the Coulomb term (dashed lightblue),
    and including the approximate NLO QED correction (dashed pink).
    }
    \label{fig:PRD_cme_abs_eta_Lm}
\end{figure}

The same behaviour is seen in the distribution in the absolute value of the pseudorapidity of the $\tau$-lepton, $|\eta_\tau|$, as shown in Fig.~\ref{fig:PRD_cme_abs_eta_Lm}.

\subsubsection{Ultraperipheral Pb--Pb collisions}

\begin{figure}
    \centering{
    \raisebox{0pt}{\includegraphics[width=0.5\columnwidth, height=0.4\columnwidth]{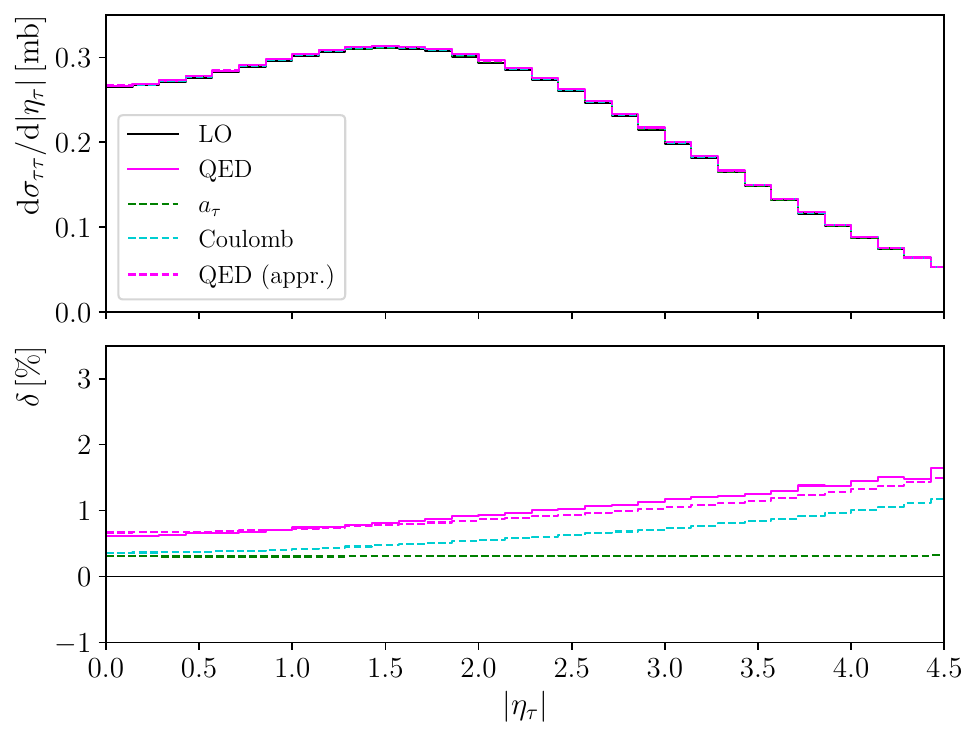}} 
    \vspace{-0.2cm}
    }
    \caption{
    Differential distribution in $|\eta_\tau|$ for $\gamma\gamma\to\tau^+\tau^-$ induced by UPCs of lead ions at $\sqrt{s_{\mr{PbPb}}}=5.02\TeV$ without phase-space cuts.
    The different curves show predictions at LO (solid black),
    including the exact NLO QED correction (solid pink),
    including the $a_\tau$-term (dashed green),
    including the Coulomb term (dashed lightblue),
    and including the approximate NLO QED correction (dashed pink).
    }
    \label{fig:PRD_chff}
\end{figure}

The LO prediction for the inclusive cross section for $\gamma\gamma\to\tau^+\tau^-$ induced by UPCs of lead ions at $\sqrt{s_{\mr{PbPb}}}=5.02\TeV$ is
\begin{align}
  \sigma^\LO_{\tau\tau} =  1.062(1)\,\mr{mb}.
\end{align}
The prediction for the relative QED correction obtained using the approximation~(\ref{eq:QED_approx}) is given by 
\begin{align}
  \delta^{a_\tau}            &= 0.308(1)\,\%,
  &
  \delta^\mr{Coul.}          &= 0.589(1)\,\%, 
  &
  \delta^\mr{QED}_\mr{appr.} &= 0.898(1)\,\%, 
\end{align}
which is in good agreement (up to $0.05\,\%$ in percent points) with the exact prediction for the QED relative correction,
\begin{align}
  \delta^\mr{QED} &= 0.944(1)\,\%. 
\end{align}
Due to the photon-flux suppression, most $\tau$-leptons are produced close to threshold, which is reflected in a significant contribution from the Coulomb term, justifying its inclusion in the approximation~(\ref{eq:QED_approx}).
Neglecting the Coulomb effect $\delta^\mr{Coul.}\!\sim0.6\,\%$ and interpreting the $a_\tau$-contribution as the whole correction, one might wrongly conclude that a value $a_\tau \approx 3 a_{\tau,\mr{SM}}^{(0)}$ is needed to reproduce the QED correction.
Similarly, the approximation~(\ref{eq:QED_approx}) reproduces the full NLO QED correction to $|\eta_\tau|$ well, see Fig.~\ref{fig:PRD_chff}.
In this case, the Coulomb term dominates the QED correction in the phase-space region where the $\tau$-leptons have large pseudorapidity.
For small values of $|\eta_\tau|$ the Coulomb and the $a_\tau$ terms are of similar size.

\subsection{Approximate NLO EW corrections to $\tau$-pair production in a realistic setup}
\label{sec:a_tau_signature}

In this section, we discuss the numerical contribution from $a_\tau^{(0)}$ to the NLO EW corrections to $\tau$-pair production including $\tau$-decays in the setup described in Sec.~\ref{sec:selection}.
We compare the full NLO EW predictions, computed as in Ref.~\cite{Dittmaier:2025ikh}, with the predictions obtained following the approximation~(\ref{eq:NLO_approx}).
Numerical results are provided for the fiducial cross section $\sigma$, the transverse momentum of the muon $\ptsub{\mu}$, the absolute value of the pseudorapidity of the muon $|\eta_\mu|$, the cosine of the angle between the muon and the positron $\cos\theta_{\mu e}$, and the acoplanarity between the muon and the positron defined as
\begin{align}
  A_{\mu e} = 1 - \frac{\Delta \phi_{\mu e}}{\pi},
\end{align}
where $\Delta \phi_{ij}$ is defined in Eq.~\eqref{eq:Delta_phi}.

\begin{figure}
    \centering{
    \raisebox{0pt}{\includegraphics[width=0.5\columnwidth, height=0.4\columnwidth]{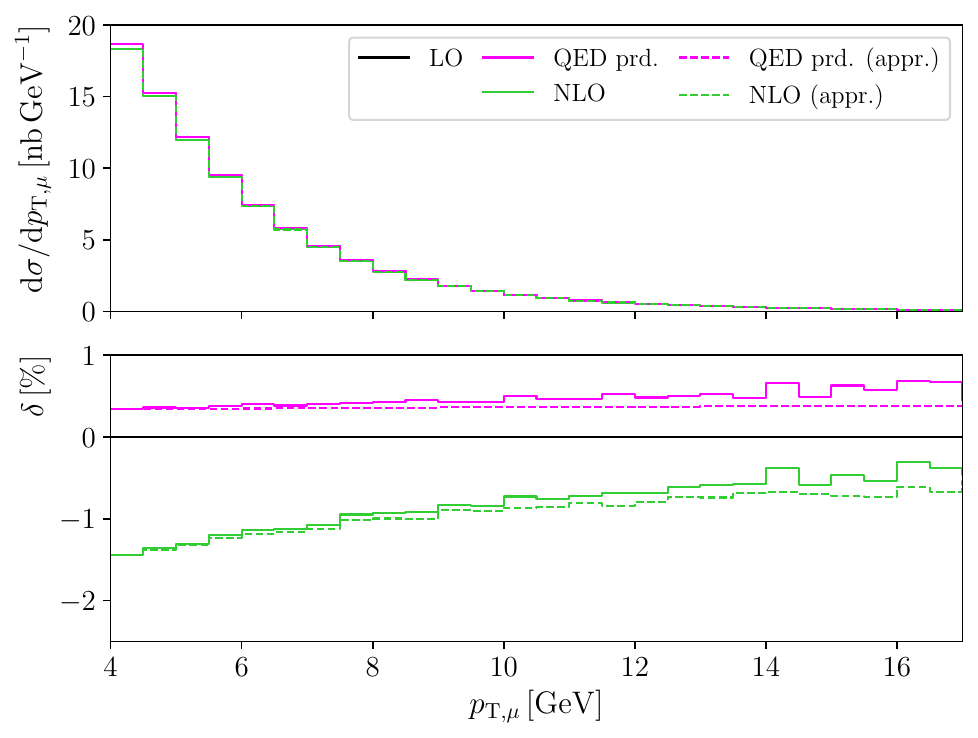}}
    \hspace{-0.3cm}
    \raisebox{0pt}{\includegraphics[width=0.5\columnwidth, height=0.4\columnwidth]{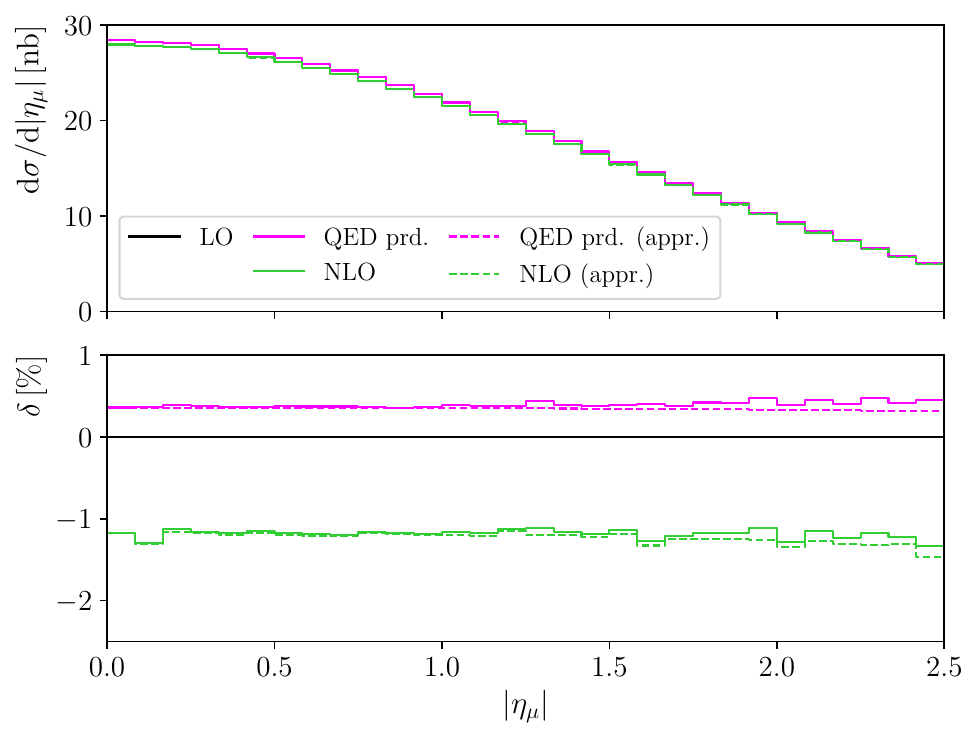}}
    \vspace{-0.7cm}
    \newline
    \vspace{0.01cm}
    \hspace{2.3cm} (a) \hspace{7.1cm} (b) \hfill
    \newline   
    \vspace{0.01cm}
    \hspace{-0.4cm}
    \raisebox{0pt}{\includegraphics[width=0.5\columnwidth, height=0.4\columnwidth]{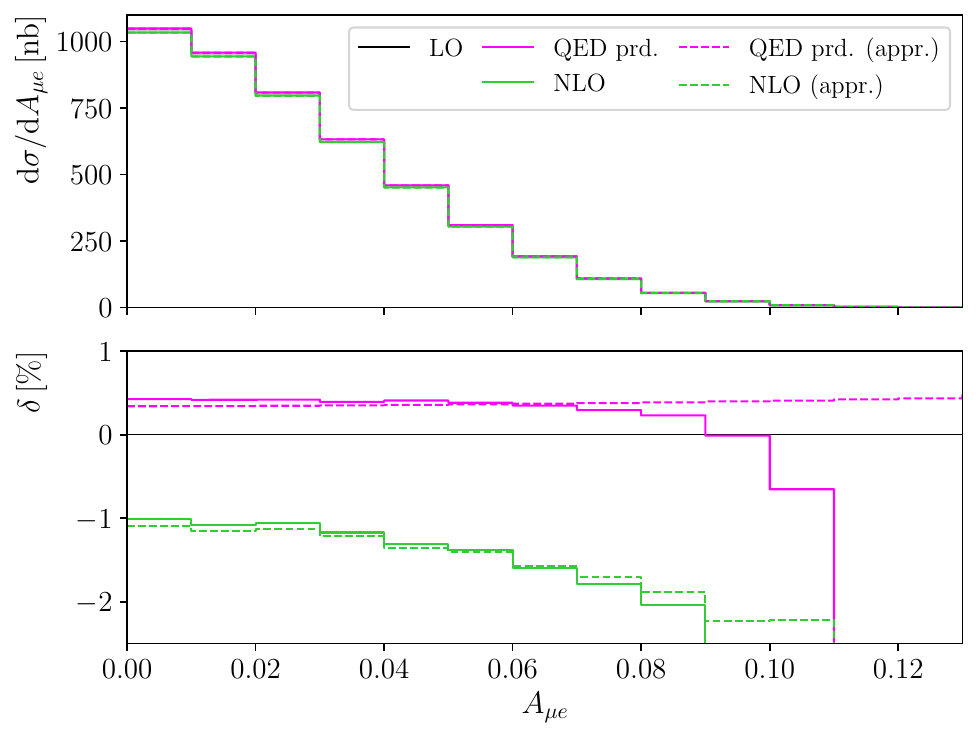}}
    \hspace{-0.2cm}
    \raisebox{0pt}{\includegraphics[width=0.5\columnwidth, height=0.4\columnwidth]{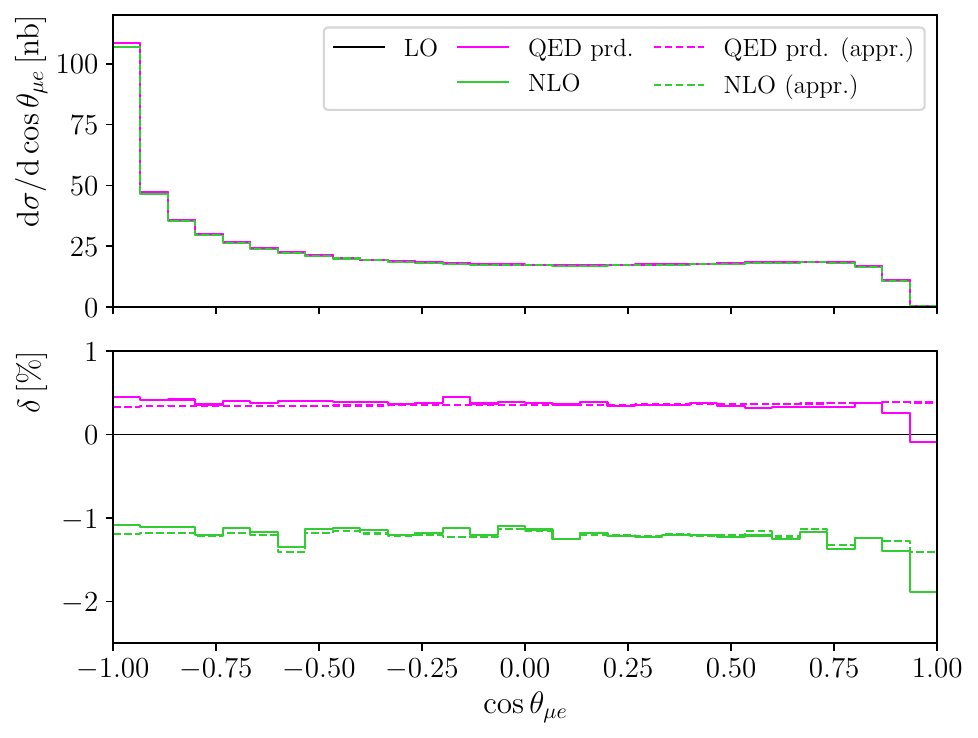}}
    \hfill
    \vspace{-0.7cm}
    \newline
    \vspace{0.01cm}
    \hspace{3.9cm} (c) \hspace{7.1cm} (d) \hfill
    \vspace{-0.2cm}
    }
    \caption{
    Comparison between full and approximate NLO EW corrections for:
    (a) the transverse momentum of the muon,
    (b) the absolute value of the pseudorapidity of the muon,
    (c) the cosine of the angle between the muon and the positron, 
    and (d) the acoplanarity between the muon and the positron.
    The different curves show: 
    the LO prediction (black), 
    the full QED correction to $\tau$-pair production (solid pink),
    the full NLO EW correction (solid green),
    the approximate QED correction to $\tau$-pair production (dashed pink),
    the approximate NLO EW correction (dashed green).
    }
    \label{fig:Approx_vs_NLO}
\end{figure}

The LO contribution to the fiducial cross section is
\begin{align}
  \sigma^\LO  =  45.877(7)\,\mr{nb}.
\end{align}
The absolute and relative NLO QED corrections to $\tau$-pair production for the full prediction~\cite{Dittmaier:2025ikh} are
\begin{align}
  \Delta\sigma^\mr{QED}_\mr{P}  &= 0.1740(4)\,\mr{nb},
  &
  \delta^\mr{QED}_\mr{P}        &= 0.3792(8)\,\%,
\end{align}
while, using the approximation~(\ref{eq:NLO_approx}), they are
\begin{align} \label{eq:appr_QED_res}
  \Delta\sigma^{a_\tau}                &= 0.1598(1)\,\mr{nb},
  &
  \delta^{a_\tau}                      &= 0.3483(1)\,\%,
  \notag \\
  \Delta\sigma^\mr{Coul.}              &= 0.0008(1)\,\mr{nb},
  &
  \delta^\mr{Coul.}                    &= 0.0017(1)\,\%,
  \notag \\
  \Delta\sigma^\mr{appr.}_\mr{QED,P}   &= 0.1606(1)\,\mr{nb},
  &
  \delta^\mr{appr.}_\mr{QED,P}         &= 0.3500(1)\,\%.
\end{align}
Due to the definition of the approximation~\eqref{eq:NLO_approx}, NLO EW corrections to $\tau^-$- and $\tau^+$-decays are the same in the full and in the approximate approach.
They are given by
\begin{align} \label{eq:res_NLO_full}
  \Delta\sigma^\NLO_\mr{D}              &= -0.3329(4)\,\mr{nb},
  &
  \delta_\mr{D} \;\;\;\,                &= -0.726(1)\mwn\,\%,
  \notag \\
  \Delta\sigma^\NLO_{\overline{\mr{D}}} &= -0.3829(6)\,\mr{nb},
  &
  \delta_{\overline{\mr{D}}} \;\;\;\,   &= -0.835(1)\mwn\,\%.
\end{align}
The differences in $\delta_\mr{D}$ and $\delta_{\overline{\mr{D}}}$ result from the decays of the $\tau^-$ and $\tau^+$ into $\mu^-$ and $e^+$, respectively.
Consequently,
\begin{align} 
  \Delta\sigma^\mr{NLO}            &= -0.5410(8)\,\mr{nb},
  &
  \delta^\mr{NLO}                  &= -1.179(2)\,\%,
  \notag \\
  \Delta\sigma^\mr{NLO}_\mr{appr.} &= -0.5552(8)\,\mr{nb},
  &
  \delta^\mr{NLO}_\mr{appr.}       &= -1.211(2)\,\%,
\end{align}
and
\begin{align} \label{eq:sigma_NLO}
  \sigma^\mr{NLO}            &= 45.366(7)\,\mr{nb},
  &
  \sigma^\mr{NLO}_\mr{appr.} &= 45.353(7)\,\mr{nb}.
\end{align}
The results in the full calculation are the same as in Ref.~\cite{Dittmaier:2025ikh} up to statistical fluctuations in the Monte Carlo integration.
The predictions for the differential distributions are shown in Fig.~\ref{fig:Approx_vs_NLO}.
The results show very good agreement between the full and the approximate NLO EW correction.
Moreover, due to the cuts on the transverse momentum of the final-state charged leptons, see Eq.~(\ref{eq:cuts}), $\tau$-leptons are mostly produced above the threshold region.
Therefore, in this phase-space region, the Coulomb term is highly suppressed and the approximated QED corrections are dominated by the $a_\tau$-contribution, see Eq.~(\ref{eq:appr_QED_res}).

\section{Implications on the physical interpretation of $\boldsymbol{a_\tau}$}
\label{sec:remarks}

The numerical results of Sec.~\ref{sec:results} show that, for most of the considered cases, the NLO QED corrections to $\tau$-pair production are well reproduced by the sum of the Coulomb term and the $a_\tau$-contributions.
However, it should be noted that the agreement between the full and the approximate corrections might actually be accidental.
In particular, in the approximation~(\ref{eq:QED_approx}), the $a_\tau$-term arises as part of the NLO QED correction to $\tau$-pair production in very specific kinematic regions of the phase space, \ie in the forward and backward regions ($t\to m_\tau^2$ and $u\to m_\tau^2$).
However, in most of the cases shown in the previous section the physical phase space is far away from the triple-on-shell region, \eg close to threshold, or excluded by selection cuts (as for the realistic setup described in Sec.~\ref{sec:selection}).
In these cases, other contributions such as self-energy, vertex, and box diagrams together with real-radiation corrections yield non-negligible contributions that are not necessarily connected to the Coulomb singularity or the magnetic moment.
These corrections each are gauge dependent and, therefore, cannot be analyzed separately. 
The full NLO QED correction is the sum of all contributions and, thus, the fact that it is in agreement with the approximation~(\ref{eq:QED_approx}) could be accidental. 
The good quality of the simple approximations~(\ref{eq:QED_approx}) and~(\ref{eq:NLO_approx}) is a very interesting observation though.

In absence of an argument beyond numerical validation, extracting information about $a_\tau$ from the comparison between data and the approximation~(\ref{eq:NLO_approx}) is not justified. 
The best that could be done is to compare data with NLO EW predictions for the full process, which contain the SM contributions to $a_\tau$, as \eg provided in Ref.~\cite{Dittmaier:2025ikh} for leptonic $\tau$-decays. 
The potential deviations between data and NLO EW prediction can be parameterized in terms of a BSM contribution $\delta^\BSM$ relative to the LO cross section,
\begin{align}
  \sigma &= 
  \sigma^\LO \Big(1 +  \delta^\NLO + \delta^\BSM + \order{\alpha^2} \Big).
\end{align}
It should be noted that, even assuming that BSM physics does not affect $\tau$-decays and, thus, that $\delta^\BSM$ only appear in $\gamma\gamma\to\tau^+\tau^-$,
there is no guarantee that $\delta^\BSM$ arises solely from contributions to $a_\tau$.
Only under the assumption that BSM physics enter just via contributions to $a_\tau$, then $\delta^\BSM = \delta^{a_\tau} - \delta^{a_\tau}_\mr{SM}$.

For all the observables studied here, the $a_\tau$-contribution at NLO manifests itself as a correction that is uniform in phase space and, therefore, there is no phase-space region more sensitive to $a_\tau$ than others.
In other words, $a_\tau$ does not leave an imprint on the shapes of the distributions at NLO.
This means that high precision is needed in the experimental determination of the fiducial cross section as well as in the theoretical simulations.
Otherwise, any uncontrolled normalization factor could be misinterpreted as $\delta^\BSM$.

On the theory side, the major source of uncertainty comes from the parametrization of the photon flux. 
Different parametrizations lead to predictions that differ by more than a $25\,\%$, see \eg Refs.~\cite{Shao:2022cly,Krauss:2026dnq,Dittmaier:2025ikh}, showing that further improvements in this regard are necessary.
As shown in Refs.~\cite{Dyndal:2020yen,Dittmaier:2025ikh}, this uncertainty can be reduced by considering normalized observables,
for instance, normalizing the fiducial cross section of the full process to the fiducial cross section for $\mu$-pair production in Pb--Pb UPCs, the photon-flux uncertainty is reduced to $\sim\!5\,\%$, see Ref.~\cite{Dittmaier:2025ikh}.
This $5\,\%$ uncertainty is more than one order of magnitude larger than the $a_\tau$-contribution of $\sim\!0.3\,\%$ to the cross-section prediction.
Thus, without reducing the uncertainty in the photon flux drastically, we do not see how the experimental constraint put on $a_\tau$ via UPCs can reach the size of the SM value (Schwinger term) of $a_\tau$.
Furthermore, an uncertainty of the same magnitude~$\sim\!5\,\%$ arises from neglecting spin correlations between the produced $\tau$-leptons, see Ref.~\cite{Dittmaier:2025ikh}.
Thus, it is crucial to include them in the theoretical predictions.

\section{Conclusion}
\label{sec:conclusion}

The production of $\tau$-lepton pairs in ultraperipheral Pb--Pb collisions is an interesting approach to the determination of the anomalous magnetic moment of the $\tau$-lepton.
This process is being studied at the LHC by the ATLAS and the CMS Collaborations.
However, the current experimental constraints obtained on $a_\tau$ using Pb--Pb UPCs data are still limited by statistical uncertainties and are not sensitive to the LO contribution to $a_\tau$ within the SM, \ie the Schwinger term. 
In the future, once this uncertainty is reduced, further subtleties have to be addressed.

In this article, we point out that the kinematical region probed by photon--photon scattering does not correspond to the triple-on-shell limit of the $\gamma\bar{\tau}\tau$ formfactor in which the anomalous magnetic moment is defined.
In the underlying diagrams, one of the $\tau$-leptons present in the $\gamma\bar{\tau}\tau$ vertices is not on its mass shell.
Therefore, care must be taken in interpreting the magnetic moment formfactor as the anomalous magnetic moment.

In order to study the imprint of $a_\tau$ in the UPC process, we construct an approximation that makes the contribution from $a_\tau$ to the NLO QED corrections to $\gamma\gamma\to\tau^+\tau^-$ explicit.
To this end, we provide a general formfactor decomposition of the $\gamma\bar{\ell}\ell$ vertex function in which no assumption is made about the on-shell conditions of the external legs.
We use this decomposition to isolate in a gauge-independent manner the $a_\tau$-contribution from the one-loop QED vertex corrections to $\tau$-pair production via photon--photon scattering.
Moreover, to reproduce the full NLO QED corrections to this process, we add a Coulomb term to our approximation that accounts for the Sommerfeld enhancement 
when $\tau$-pairs are produced near the threshold region.
Note that in our approximation, real-radiation effects are not accounted for and, therefore, it is not expected that the approximations works for observables sensitive to radiation off the produced $\tau$-leptons. 

We compare the full NLO QED correction to inclusive $\tau$-pair production with the approximate NLO QED correction.
This comparison is carried out for partonic photon--photon collisions at fixed centre-of-mass energy and for Pb--Pb UPCs.
For fixed centre-of-mass energies, it is found that the approximation agrees with the full NLO QED correction up to about $0.1\,\%$ (percent points) for $\sqrt{s_{\gamma\gamma}} \lesssim 10\GeV$. 
Above this energy, the approximation quality significantly degrades.
For inclusive $\tau$-pair production induced by Pb--Pb UPCs, the approximation is in good agreement with the full QED correction for the inclusive cross section and for $|\eta_\tau|$.
Additionally, we study a realistic scenario for the process by considering $\tau$-lepton pairs decaying into a muon and a positron.
In this case, we also find good agreement between our approximation and the full NLO EW correction. 
Moreover, we see that, due to the fiducial phase-space region under consideration, the Coulomb term becomes negligible. 
The full NLO QED correction to $\tau$-pair production is thus well described solely by the $a_\tau$-contribution.

Although the good numerical quality of the approximation is an interesting observation, we point out that the agreement between the approximated and the full predictions might be accidental since there is no argument beyond numerical agreements that justifies it.
Therefore, extracting $a_\tau$ from UPC data confronted with LO predictions dressed with some generic $a_\tau$-contribution instead of properly embedding $a_\tau$ in higher-order predictions is conceptually limited to the level of QED corrections to the $\gamma\gamma\to\tau^+\tau^-$ process, which are of the order of $0.4\,\%$. 
A first step beyond this limit can be made by taking the SM contribution $a_\tau^\mr{SM}$ (Schwinger term) as part of the NLO prediction for the photon--photon process and constrain an additional generic BSM contribution to $a_\tau$ by comparing this prediction with UPC data.
Moreover, our numerical results clearly demonstrate that the shapes of distributions are rather insensitive to contributions linear in $a_\tau$ so that any constraint on $a_\tau$ via UPC cross sections originates from the normalization of the cross section. 
Even taking the ratio of $\tau^+\tau^-$ and $\mu^+\mu^-$ cross sections, the uncertainty in the photon flux is currently of the order of $5\,\%$, which severely limits the precision of $a_\tau$ extraction from UPC cross sections.
Reducing the uncertainties in the photon flux significantly is therefore compulsory to further tighten experimental constraints on $a_\tau$ via UPCs.

\section*{Acknowledgements}

The authors acknowledges support by the German Research Foundation (DFG) through the Research Training Groups RTG2044 and RTG3186, and through grant no INST 39/963-1 FUGG (bwForCluster NEMO) as well as the state of Baden-Württemberg through bwHPC.

\appendix
\section*{Appendix}

\section{Formfactor decomposition of the $\boldsymbol{\gamma\bar{\ell}\ell}$ vertex function}
\label{app:all_construction}

In this appendix, we sketch the derivation of the formfactor decomposition of the $\gamma\bar{\ell}\ell$ vertex function provided in Eq.~(\ref{eq:all_vertex_function}), following the conventions of Ref.~\cite{Denner:2019vbn} for field-theoretical quantities.
The vertex function $\Gamma_\mu^{\gamma\bar{\ell}\ell}(k,\bar{p},p)$ is a $4\!\times\!4$ matrix in Dirac space with one open Lorentz index.
Consequently, it can be expanded in a complete basis spanned by the 16 Dirac matrices,
\begin{align} \label{eq:Dirac_basis}
  \mc{B} = \{\mbb{1}_4, \gamma_5, \gamma^\alpha, \gamma^\alpha\gamma_5, \sigma^{\alpha\beta}\}_{\alpha,\beta=0,\ldots,3},
\end{align}
with 
\begin{align} \label{eq:gamma_5_sigma_munu}
  \gamma_5 
  &\equiv \ri\gamma^0\gamma^1\gamma^2\gamma^3 
  = - \frac{\ri}{4!}\epsilon_{\alpha\beta\delta\xi}\gamma^\alpha\gamma^\beta\gamma^\delta\gamma^\xi,
  \notag \\
  \sigma^{\alpha\beta} 
  &\equiv \frac{\ri}{2}[\gamma^\alpha, \gamma^\beta]
  = \ri(g^{\alpha\beta} - \gamma^{\beta}\gamma^{\alpha})
  = \ri(\gamma^{\alpha}\gamma^{\beta} - g^{\alpha\beta}),
\end{align}
the Levi--Civita tensor $\varepsilon^{\mu\nu\rho\sigma}$ ($\varepsilon^{0123} = 1$), and with vector-valued coefficients, see \eg Ref.~\cite{Itzykson:1980rh}.
In detail, this means
\begin{align} \label{eq:vertex_decomposition}
  \Gamma_\mu^{\gamma\bar{\ell}\ell}(k,\bar{p},p) 
  =&\; a_\mu(k,\bar{p},p) \mbb{1}_{4}
  + a_{5,\mu}(k,\bar{p},p) \gamma_5
  + b_{\mu\alpha}(k,\bar{p},p) \gamma^{\alpha}
  + b_{5,\mu\alpha}(k,\bar{p},p) \gamma^{\alpha}\gamma_5
  \notag \\
  &+ \frac{1}{2}c_{\mu\alpha\beta}(k,\bar{p},p) \sigma^{\alpha\beta},
\end{align}
where the index $\mu$ corresponds to a Lorentz index.
Note that the indices $\alpha,\beta = 0,1,2,3$ are used to denote different coefficients.
A sum over all their possible values has been assumed in Eq.~(\ref{eq:vertex_decomposition}).
The coefficients $c_{\mu\alpha\beta}$ are antisymmetric under $\alpha\leftrightarrow\beta$ and have been multiplied by a factor $\frac{1}{2}$ in order to keep $\alpha$ and $\beta$ unconstrained in the sum.
As it will become clear in App.~\ref{app:trans_prop}, the indices $\alpha$ and $\beta$ correspond to Lorentz indices (which render the structures carrying them Lorentz covariants).
As rank-$1$, rank-$2$, and rank-$3$ tensors, the coefficients $a_\mu$, $a_{5,\mu}$, $b_{\mu\alpha}$, $b_{5,\mu\alpha}$, and $c_{\mu\alpha\beta}$ can be built from the set of available irreducible tensors, \ie
the trivial scalar $1$, 
the two independent momenta 
\begin{align} \label{eq:independent_momenta}
  &k^\mu = -(\bar{p}^\mu + p^\mu), 
  &\bar{k}^\mu = \bar{p}^\mu - p^\mu,
\end{align}
the metric $g^{\mu\nu}$ of Minkowski space,
and the Levi-Civita symbol $\epsilon^{\mu\nu\rho\sigma}$.
From this set of irreducible tensors, one can build the following sets of linearly independent rank-$1$, rank-$2$, and rank-$3$ tensors antisymmetric $\alpha\leftrightarrow\beta$:
\begin{align} \label{eq:tensor_structures}
  \mathbb{T}_{1} = \{
  &k^{\mu},\; \bar{k}^{\mu}\}, 
  \notag \\
  \mathbb{T}_{2} = \{
  &g^{\mu\alpha},\;
  k^{\mu}k^{\alpha},\; k^{\mu} \bar{k}^{\alpha},\; \bar{k}^{\mu}k^{\alpha},\; 
  \bar{k}^{\mu}\bar{k}^{\alpha},\; 
  \epsilon^{\mu\alpha\rho\sigma}k_{\rho}\bar{k}_{\sigma}\},
  \notag \\
  \mathbb{T}_{3}^\mr{A} = \{
  &g^{\mu\alpha}k^{\beta} - g^{\mu\beta}k^{\alpha},\;
  g^{\mu\alpha}\bar{k}^{\beta} - g^{\mu\beta}\bar{k}^{\alpha},\;
  k^{\mu} (k^{\alpha} \bar{k}^{\beta} - \bar{k}^{\alpha}  k^{\beta}),\;
  \bar{k}^{\mu}(k^{\alpha} \bar{k}^{\beta} - \bar{k}^{\alpha} k^{\beta}),
  \notag \\
  &k^{\mu}\epsilon^{\alpha\beta\rho\sigma}k_{\rho}\bar{k}_{\sigma},\;
  \bar{k}^{\mu}\epsilon^{\alpha\beta\rho\sigma}k_{\rho}\bar{k}_{\sigma},\;
    \epsilon^{\mu\alpha\beta\rho}k_{\rho},\;
  \epsilon^{\mu\alpha\beta\rho}\bar{k}_{\rho}
  \}.
\end{align}
Note that other antisymmetric rank-$3$ tensors as, for instance, 
$(\epsilon_{\mu\alpha\rho\sigma}k_{\beta}-\epsilon_{\mu\beta\rho\sigma}k_{\alpha}) k^{\rho}\bar{k}^{\sigma}$
or
$(\epsilon_{\mu\alpha\rho\sigma}\bar{k}_{\beta}-\epsilon_{\mu\beta\rho\sigma}\bar{k}_{\alpha}) k^{\rho}\bar{k}^{\sigma}$
are linearly dependent from the other rank-$3$ tensors. 
To show this, recall the Schouten identity, stating that in a $4$-dimensional space there are no totally antisymmetric rank-$5$ tensors and, thus, 
\begin{align}
  k^\mu\epsilon^{\alpha\beta\rho\sigma} 
  + k^\alpha\epsilon^{\beta\rho\sigma\mu} 
  + k^\beta\epsilon^{\rho\sigma\mu\alpha} 
  + k^\rho\epsilon^{\sigma\mu\alpha\beta}
  + k^\sigma\epsilon^{\mu\alpha\beta\rho} &= 0,
  \notag \\
  \bar{k}^\mu\epsilon^{\alpha\beta\rho\sigma} 
  + \bar{k}^\alpha\epsilon^{\beta\rho\sigma\mu} 
  + \bar{k}^\beta\epsilon^{\rho\sigma\mu\alpha} 
  + \bar{k}^\rho\epsilon^{\sigma\mu\alpha\beta}
  + \bar{k}^\sigma\epsilon^{\mu\alpha\beta\rho} &= 0.
\end{align}
By contracting these identities with $k_{\rho}$ and $\bar{k}_\sigma$, one finds
\begin{align}
  (k^\beta\epsilon^{\mu\alpha\rho\sigma}
  - k^\alpha\epsilon^{\mu\beta\rho\sigma})k_\rho\bar{k}_\sigma 
  &= - k^\mu\epsilon^{\alpha\beta\rho\sigma}k_\rho\bar{k}_\sigma 
  + k^2\epsilon^{\mu\alpha\beta\sigma}\bar{k}_\sigma 
  - (k\cdot\bar{k})\epsilon^{\mu\alpha\beta\rho}k_\rho,
  \notag \\
  (\bar{k}^\beta\epsilon^{\mu\alpha\rho\sigma}
  - \bar{k}^\alpha\epsilon^{\mu\beta\rho\sigma})k_\rho\bar{k}_\sigma
  &= - \bar{k}^\mu\epsilon^{\alpha\beta\rho\sigma}k_\rho\bar{k}_\sigma
  + (k\cdot\bar{k})\epsilon^{\mu\alpha\beta\sigma}\bar{k}_\sigma
  - \bar{k}^2\epsilon^{\mu\alpha\beta\rho}k_\rho.
\end{align}
Using the tensor structures of Eq.~(\ref{eq:tensor_structures}), the general $\gamma\bar{\ell}\ell$ vertex function can be expressed as
\begin{align} \label{eq:tensor_basis}
  \mhl\Gamma_\mu^{\gamma\bar{\ell}\ell}(k,\bar{p},p) =&\;
  k_{\mu} f_{1}
  + \bar{k}_{\mu} f_{2}
  + k_{\mu} \gamma_5 f_{3}
  + \bar{k}_{\mu} \gamma_5 f_{4} 
  + \gamma_{\mu} f_{5}
  + k_{\mu}\slashed{k} f_{6} 
  + k_{\mu}\slashed{\bar{k}} f_{7} 
  + \bar{k}_{\mu}\slashed{k} f_{8} 
  \notag \\
  \mhl&+ \bar{k}_{\mu}\slashed{\bar{k}} f_{9} 
  + \epsilon_{\mu\alpha\rho\sigma}k^{\rho}\bar{k}^{\sigma}\gamma^\alpha f_{10}  
  + \gamma_{\mu}\gamma_5 f_{11}
  + k_{\mu}\slashed{k}\gamma_5 f_{12} 
  + k_{\mu}\slashed{\bar{k}}\gamma_5 f_{13}
  + \bar{k}_{\mu}\slashed{k}\gamma_5 f_{14} 
  \notag \\
  \mhl&+ \bar{k}_{\mu}\slashed{\bar{k}}\gamma_5 f_{15} 
  + \epsilon_{\mu\alpha\rho\sigma}k^{\rho}\bar{k}^{\sigma}\gamma^{\alpha}\gamma_5 f_{16} 
  + \sigma_{\mu\alpha}k^\alpha f_{17}
  + \sigma_{\mu\alpha}\bar{k}^\alpha f_{18}
  + k_{\mu}\sigma^{\alpha\beta}k_{\alpha} \bar{k}_{\beta} f_{19}
  \notag \\
  \mhl&+ \bar{k}_{\mu}\sigma^{\alpha\beta}k_{\alpha} \bar{k}_{\beta} f_{20}
  + k_\mu\epsilon_{\alpha\beta\rho\sigma}k^\rho\bar{k}^\sigma\sigma^{\alpha\beta} f_{21}
  + \bar{k}_\mu\epsilon_{\alpha\beta\rho\sigma}k^\rho\bar{k}^\sigma\sigma^{\alpha\beta} f_{22}
  \notag \\
  \mhl&+ \epsilon_{\mu\alpha\beta\rho}k^{\rho} \sigma^{\alpha\beta} f_{23}
  + \epsilon_{\mu\alpha\beta\rho}\bar{k}^{\rho}\sigma^{\alpha\beta} f_{24},
\end{align}
where $f_i = f_i(k^2,\bar{p}^2,p^2)$.
Here, the unit matrix $\mathbb{1}_4$ has been omitted to simplify the notation and the slash notation $\slashed{v} \equiv \gamma^\mu v_\mu$ is used.
In this basis, it is not obvious which covariant structures contribute in different kinematical situations.
Therefore, we perform a change of basis that makes explicit which terms vanish if different particles are set on-shell.


Inspired by the equations of motion for free fermions and antifermions with momentum $q$ ($q^2=m^2$),
\begin{align}
  (\slashed{q}-m)u(q) = 0, 
  &
  &\bar{v}(q)(\slashed{q}+m) = 0,
\end{align}
we introduce the operators $\Lambda_{\pm}(q)$ defined in Eq.~(\ref{eq:on-shell_operators}) for general off-shell momentum $q$. 
These operators fulfil the completeness relation 
\begin{align}  \label{eq:completeness_on-shell_operators}
  \Lambda_{+}(q) + \Lambda_{-}(q) = \mathbb{1}_4,
\end{align}
and the anticommutation relations,
\begin{align} \label{eq:anticommutation_on-shell_operators}
  \{\Lambda_{\pm}(q),\gamma_5\} &= \gamma_5, \notag \\
  \{\Lambda_{\pm}(q),\gamma^\mu\} &= \gamma^\mu \pm \frac{q^\mu}{m}, \notag \\
  \{\Lambda_{+}(q),\Lambda_{-}(q)\} &= \frac{m^2 - q^2}{2m^2}, \notag \\
  \{\Lambda_{\pm}(q),\Lambda_{\pm}(q^\prime)\} 
  &=\frac{q \cdot q^\prime - m^2}{2m^2} + \Lambda_\pm(q) + \Lambda_\pm(q^\prime), \notag \\
  \{\Lambda_{\pm}(q),\Lambda_{\mp}(q^\prime)\} 
  &=\frac{m^2 - q \cdot q^\prime}{2m^2} \pm \big[\Lambda_+(q) - \Lambda_+(q^\prime)\big].
\end{align}
Moreover, the square of the operators $\Lambda_{\pm}(q)$ is given by
\begin{align} \label{eq:square_on-shell_operators}
  &\Lambda^2_{\pm}(q) = \Lambda_{\pm}(q) + \frac{q^2-m^2}{4m^2},
\end{align}
\ie $\Lambda_\pm(q)$ are projectors if the momentum $q$ is on the fermion's mass shell.
The listed properties can be easily derived from the fundamental anticommutation relation of Dirac matrices 
\begin{align} \label{eq:anticommutation_gammas}
  &\{\gamma_\mu,\gamma_\nu\} = 2g_{\mu\nu}, 
  &\{\gamma_\mu,\gamma_5\} = 0.
\end{align}

In the following, we provide relations that allow us to replace the covariant structures in Eq.~(\ref{eq:tensor_basis}) by new covariant structures expressed in terms of $\Lambda_\pm$ operators. 
The idea is to express the Lorentz indices that are contracted in the covariant structures in terms of the operators $\Lambda_+(\bar{p})$ and $\Lambda_-(p)$ using the definitions in Eq.~(\ref{eq:gamma_5_sigma_munu}) together with the identities
\begin{align} \label{eq:Chisholm}
  \epsilon^{\mu\nu\rho\sigma}\gamma_5 =&\; 
  \ri(\gamma^\mu\gamma^\nu\gamma^\rho\gamma^\sigma
  - g^{\mu\nu}\gamma^\rho\gamma^\sigma
  + g^{\mu\rho}\gamma^\nu\gamma^\sigma  
  - g^{\mu\sigma}\gamma^\nu\gamma^\rho
  - g^{\nu\rho}\gamma^\mu\gamma^\sigma
  + g^{\nu\sigma}\gamma^\mu\gamma^\rho
  \notag \\
  &- g^{\rho\sigma}\gamma^\mu\gamma^\nu
  + g^{\mu\nu}g^{\rho\sigma}
  - g^{\mu\rho}g^{\sigma\nu}
  + g^{\mu\sigma}g^{\nu\rho}),
  \notag \\
  \epsilon^{\mu\nu\rho\sigma} \gamma_\mu \gamma_5 =&\;
  \ri(\gamma^\nu\gamma^\rho\gamma^\sigma - g^{\nu\rho}\gamma^\sigma + g^{\nu\sigma}\gamma^\rho - g^{\rho\sigma}\gamma^\nu),
  \notag \\
  \epsilon^{\mu\nu\rho\sigma} \sigma_{\mu\lambda} \gamma_5 =&\;
  \gamma^\nu\gamma^\rho \delta^{\sigma}_{\lambda} 
  - \gamma^\nu\gamma^\sigma \delta^{\rho}_{\lambda} 
  + \gamma^\rho\gamma^\sigma \delta^{\nu}_{\lambda}  
  - g^{\sigma\rho}\delta^{\nu}_{\lambda}
  + g^{\nu\sigma}\delta^{\rho}_{\lambda} 
  - g^{\nu\rho}\delta^{\sigma}_{\lambda}
  \notag \\
  =&-\ri(\sigma^{\nu\rho}\delta^\sigma_\lambda - \sigma^{\nu\sigma}\delta^\rho_\lambda + \sigma^{\rho\sigma}\delta^\nu_\lambda),
  \notag \\
  \epsilon^{\mu\nu\rho\sigma} \sigma_{\mu\nu}\gamma_5 =&
  - 2 \ri \sigma^{\rho\sigma},  
\end{align}
which are valid in four space--time dimensions.
Moreover, the relations~(\ref{eq:anticommutation_on-shell_operators}) are used to place $\Lambda_+(\bar{p})$ always to the left and $\Lambda_-(p)$ always to the right.
In this way, some of the covariant structures present in Eq.~(\ref{eq:tensor_basis}) can be replaced by more convenient ones using
\begin{align} \label{eq:contractions}
  \slashed{k} =&\; 
  2m\Lambda_-(p) - 2m\Lambda_+(\bar{p}), 
  \notag \\
  \slashed{\bar{k}} =&\; 
  2m\Lambda_-(p) + 2m\Lambda_+(\bar{p}) - 2m\mathbb{1}_4,
  \notag \\
  \slashed{k}\gamma_5 =&
  - 2m\gamma_5\Lambda_-(p) - 2m\Lambda_+(\bar{p})\gamma_5 + 2m\gamma_5 , 
  \notag \\
  \slashed{\bar{k}}\gamma_5 =&
  - 2m\gamma_5\Lambda_-(p) + 2m\Lambda_+(\bar{p})\gamma_5,
  \notag \\
  \ri\epsilon_{\mu\alpha\rho\sigma}\gamma^\alpha k^{\rho}\bar{k}^{\sigma} =&\; 
  -8m^2\Lambda_+(\bar{p})\gamma_\mu\gamma_5\Lambda_-(p) 
  + 4m^2\gamma_\mu\gamma_5\Lambda_-(p)
  - 2m\gamma_5\Lambda_-(p) k_\mu
  + 2m\gamma_5\Lambda_-(p) \bar{k}_\mu
  \notag \\
  &+ 4m^2\Lambda_+(\bar{p})\gamma_\mu\gamma_5
  - 2m\Lambda_+(\bar{p})\gamma_5 k_\mu
  - 2m\Lambda_+(\bar{p})\gamma_5 \bar{k}_\mu
  \notag \\
  &- (2m^2 + k^2 - p^2 - \bar{p}^2)\gamma_\mu\gamma_5 
  + 2m\gamma_5k_\mu,
  \notag \\
  \ri\epsilon_{\mu\alpha\rho\sigma}\gamma^\alpha k^{\rho}\bar{k}^{\sigma}\gamma_5
  =&\;
  8m^2\Lambda_+(\bar{p})\gamma_\mu\Lambda_-(p) 
  - 4m^2\gamma_\mu\Lambda_-(p)
  + 2m\Lambda_-(p) k_\mu
  -2m\Lambda_-(p) \bar{k}_\mu
  \notag \\
  &- 4m^2\Lambda_+(\bar{p})\gamma_\mu
  - 2m\Lambda_+(\bar{p}) k_\mu
  - 2m\Lambda_+(\bar{p})\bar{k}_\mu
  \notag \\
  &+ (2m^2 - k^2 + p^2 + \bar{p}^2)\gamma_\mu 
  + 2m \bar{k}_\mu,
  \notag \\
  \ri \sigma_{\mu\alpha}k^\alpha =&
  - 2m \gamma_\mu \Lambda_-(p) - 2m\Lambda_+(\bar{p})\gamma_\mu + 2m\gamma_\mu
  + \bar{k}_\mu ,
  \notag \\
  \ri\sigma_{\mu\alpha}\bar{k}^\alpha =&
  -2 m \gamma_\mu \Lambda_-(p)
  + 2 m\Lambda_+(\bar{p})\gamma_\mu
  + k_\mu,
  \notag \\
  \ri \sigma_{\alpha\beta}k^\alpha\bar{k}^\beta =&\; 
  8m^2\Lambda_+(\bar{p})\Lambda_-(p) 
  - 4m^2\Lambda_-(p) 
  - 4m^2\Lambda_+(\bar{p})
  + (2m^2 + k^2 - p^2 - \bar{p}^2),
  \notag \\
  \ri\sigma_{\mu\alpha}\gamma_5k^\alpha =&\;
  2 m \gamma_\mu\gamma_5\Lambda_-(p)
  - 2 m\Lambda_+(\bar{p})\gamma_\mu\gamma_5
  + \gamma_5\bar{k}_\mu,
  \notag \\
  \epsilon_{\mu\alpha\beta\rho}\sigma^{\alpha\beta}k^{\rho} =&
  -4m\gamma_\mu\gamma_5\Lambda_-(p) 
  + 4m\Lambda_+(\bar{p})\gamma_\mu\gamma_5 
  - 2\gamma_5\bar{k}_\mu,
  \notag \\
  \epsilon_{\mu\alpha\beta\rho}\sigma^{\alpha\beta}\bar{k}^{\rho} =&
  - 4m\gamma_\mu\gamma_5\Lambda_-(p) 
  - 4m\Lambda_+(\bar{p})\gamma_\mu\gamma_5 
  + 4m\gamma_\mu\gamma_5
  - 2\gamma_5k_\mu,
  \notag \\
  \epsilon_{\alpha\beta\rho\sigma} \sigma^{\alpha\beta} k^{\rho}\bar{k}^{\sigma}  =&\; 
  16m^2\Lambda_+(\bar{p})\gamma_5\Lambda_-(p) 
  - 8m^2 \gamma_5\Lambda_-(p)
  - 8m^2\Lambda_+(\bar{p})\gamma_5
  \notag \\
  &+ 2(2m^2 - k^2 + p^2 + \bar{p}^2)\gamma_5.
\end{align}
In terms of covariants involving $\Lambda_+(\bar{p})$ and $\Lambda_-(p)$ instead of $\slashed{k}$ and $\slashed{\bar{k}}$, the vertex function $\Gamma^{\gamma\bar{\ell}\ell}$ can be written as
\begin{align} \label{eq:all_vertex_function_app}
  \Gamma_\mu^{\gamma\bar{\ell}\ell}(k,\bar{p},p) = 
  e\bigg[&
  \gamma_\mu \,g_{1}
  + \gamma_\mu\gamma_5 \,g_{2}
  + \frac{\ri\sigma_{\mu\nu}k^\nu}{2m} \,g_{3}
  + \frac{\sigma_{\mu\nu}\gamma_5k^\nu}{2m} \,g_{4} 
  + \frac{\ri k_\mu}{2m}  \,g_{5}
  + \frac{k_\mu}{2m} \gamma_5 \,g_{6} 
  \mhl \notag \\
  &+ \big[\Lambda_+(\bar{p})\gamma_\mu + \gamma_\mu\Lambda_-(p)\big]\,g_{7} 
  + \big[\Lambda_+(\bar{p})\gamma_\mu\gamma_5 + \gamma_\mu\gamma_5\Lambda_-(p)\big]\,g_{8}
  \mhl \notag \\
  &+  \ri\big[\Lambda_+(\bar{p})\gamma_\mu - \gamma_\mu\Lambda_-(p)\big]\,g_{9} 
  + \ri\big[\Lambda_+(\bar{p})\gamma_\mu\gamma_5 - \gamma_\mu\gamma_5\Lambda_-(p)\big]\,g_{10}
  \mhl \notag \\
  &+ \frac{\bar{k}_\mu}{2m}\big[\Lambda_+(\bar{p}) + \Lambda_-(p)\big]\,g_{11}
  + \frac{\ri\bar{k}_\mu}{2m}\big[\Lambda_+(\bar{p})\gamma_5 + \gamma_5\Lambda_-(p)\big]\,g_{12}
  \mhl \notag \\
  &+  \frac{\ri\bar{k}_\mu}{2m}\big[\Lambda_+(\bar{p}) - \Lambda_-(p)\big]\,g_{13}   
  + \frac{\bar{k}_\mu}{2m}\big[\Lambda_+(\bar{p})\gamma_5 - \gamma_5\Lambda_-(p)\big]\,g_{14} 
  \mhl \notag \\
  &+ \frac{\ri k_\mu}{2m}\big[\Lambda_+(\bar{p}) + \Lambda_-(p) \big]\,g_{15}
  + \frac{k_\mu}{2m}\big[\Lambda_+(\bar{p})\gamma_5 + \gamma_5\Lambda_-(p)\big]\,g_{16}  
  \mhl\notag \\
  &+ \frac{k_\mu}{2m}\big[\Lambda_+(\bar{p}) - \Lambda_-(p) \big]\,g_{17}
  + \frac{\ri k_\mu}{2m}\big[\Lambda_+(\bar{p})\gamma_5 - \gamma_5\Lambda_-(p)\big]\,g_{18}  
  \mhl\notag \\
  &+ \Lambda_+(\bar{p})\gamma_\mu\Lambda_-(p) \,g_{19}
  + \Lambda_+(\bar{p})\gamma_\mu\gamma_5\Lambda_-(p) \,g_{20}
  \mhl\notag \\
  &+ \frac{\bar{k}_\mu}{2m}\Lambda_+(\bar{p})\Lambda_-(p) \,g_{21}
  + \frac{\ri \bar{k}_\mu}{2m}\Lambda_+(\bar{p})\gamma_5\Lambda_-(p) \,g_{22}
  \mhl\notag \\
  &+ \frac{\ri k_\mu}{2m}\Lambda_+(\bar{p})\Lambda_-(p) \,g_{23}
   + \frac{k_\mu}{2m}\Lambda_+(\bar{p})\gamma_5\Lambda_-(p) \,g_{24}\bigg]
  \mhl,
\end{align}
where we introduce the global prefactor $e$ to come closer to the standard conventions. 
Additionally, we add the prefactor $\frac{1}{2m}$ in the terms proportional to $k^\mu$ or $\bar{k}^\mu$ so that all functions $g_i \equiv g_i(k^2,\bar{p}^2,p^2)$ are dimensionless scalar functions.
Moreover, we keep the contractions $\ri\sigma_{\mu\nu}k^\nu$ instead of $\bar{k}^\mu$ and $\sigma_{\mu\nu}\gamma_5k^\nu$ instead of $\bar{k}^\mu\gamma_5$ for later convenience.
The linear combinations of $\Lambda_+(\bar{p})$ and $\Lambda_-(p)$ are chosen such that different Lorentz structures do not mix under $\mc{C}$ transformations, see App.~\ref{app:trans_prop}.
Finally, a factor of $\ri$ has been added to some of the covariant structures such that the $\mc{CPT}$ invariance of the effective action\footnotemark,
\footnotetext{Here and in the following, we consider $A^\mu(x)$, $\psi(x)$, and $\bar{\psi}(x)$ as field functions rather than field operators.}
\begin{align} \label{eq:effective_action}
  \Gamma[A,\bar{\psi},\psi] =
  \ldots +
  \int\!\rd^4 x \int\!\rd^4 y \int\!\rd^4 z \,
  A^\mu(x) \bar{\psi}(y) 
  \Gamma_\mu^{\gamma\bar{\ell}\ell}(x,y,z)
  \psi(z),
\end{align}
with 
\begin{align} 
  \Gamma_\mu^{\gamma\bar{\ell}\ell}(x,y,z) =&
  \int\!\frac{\rd^4 k}{(2\pi)^4} 
  \int\!\frac{\rd^4 \bar{p}}{(2\pi)^4}
  \int\!\frac{\rd^4 p}{(2\pi)^4}\,
  e^{\ri(kx + \bar{p}y + pz)}
  (2\pi)^4\delta(k+\bar{p}+p)
  \Gamma_\mu^{\gamma\bar{\ell}\ell}(k,\bar{p},p),
\end{align}
yields the constraint 
$g_i(k^2,\bar{p}^2,p^2) = g^*_i(k^2,p^2,\bar{p}^2)\big|_{\ri\epsilon\to-\ri\epsilon}$, for $i=1,\ldots,24$, where $\ri\epsilon\to-\ri\epsilon$ indicates that absorptive parts of loop integrals change sign (compensating for the sign change due to complex conjugation, indicated by a star),  see App.~\ref{app:trans_prop}.

\section{Transformation properties of the $\boldsymbol{\gamma\bar{\ell}\ell}$ vertex function}
\label{app:trans_prop}

In the following, we discuss the transformation properties of the $\Gamma_\mu^{\gamma\bar{\ell}\ell}(k,\bar{p},p)$ vertex function, see \eg Refs.~\cite{Itzykson:1980rh,Giunti:2007ry}.
In detail, we use its transformation behaviour under special Lorentz transformations to show that the indices $\alpha$ and $\beta$ in Eq.~(\ref{eq:vertex_decomposition}) correspond to Lorentz indices.
Additionally, we provide the transformation behaviour under the discrete symmetries---parity $\mc{P}$, charge conjugation $\mc{C}$, $\mc{CP}$, and $\mc{CPT}$---together with the relations implied for the formfactors $g_i$ if these transformations are preserved by the $\gamma\bar{\ell}\ell$ interaction.
To this end, we consider that $\Gamma_\mu^{\gamma\bar{\ell}\ell}$ appears in one of the terms in the Volterra series of the effective action $\Gamma[A,\bar{\psi},\psi]$ as shown in Eq.~(\ref{eq:effective_action}).
Furthermore, we derive constraints on the formfactors by requiring the effective action to be invariant under specific transformations, \ie
\begin{align} \label{eq:linear_transformed_action}
  \Gamma^\prime[A^\prime,\bar{\psi}^\prime,\psi^\prime] = \Gamma[A,\bar{\psi},\psi],
\end{align}
where $\Gamma^\prime[A^\prime,\bar{\psi}^\prime,\psi^\prime]$ denotes the transformed effective action in terms of transformed fields.

\subsection*{Special Lorentz transformations}

Under a special Lorentz transformation $\Lambda\in\mc{L}^\uparrow_+$, with $\mc{L}^\uparrow_+$ denoting the proper Lorentz group, Minkowski coordinates transform as
\begin{align}
  x^\mu 
  \xlongrightarrow{\Lambda}
  x_\Lambda^{\mu} = \Lambda^\mu_{\mwm\nu}x^\nu,
\end{align}
with $\det\Lambda = 1$ and $\Lambda^0_{\mwm0} \geq 1$.
Moreover, the fields transform according to
\begin{align} \label{eq:Lorentz_fields}
  \psi(x) 
  &\xlongrightarrow{\Lambda}
  \psi_\Lambda(x_\Lambda) 
  = S(\Lambda)\psi(x),
  \notag \\
  \bar{\psi}(x) 
  &\xlongrightarrow{\Lambda} 
  \bar{\psi}_\Lambda(x_\Lambda) 
  = \bar{\psi}(x)S^{-1}(\Lambda),
  \notag \\
  A^\mu(x) 
  &\xlongrightarrow{\Lambda} 
  A_\Lambda^{\mu}(x_\Lambda) 
  = \Lambda^{\mu}_{\mwn\nu} A^{\nu}(x).
\end{align}
The matrix $S(\Lambda)$ is given by the matrix representation of the linear transformation $\Lambda$ in the $D^{\left(\frac{1}{2},0\right)}\oplus D^{\left(0,\frac{1}{2}\right)}$ representation of the Lorentz group.
It fulfils the condition,
\begin{align} \label{eq:condition_S}
  S^{-1}(\Lambda)\gamma^\mu S(\Lambda) = \Lambda^{\mu}_{\mwn\nu}\gamma^\nu.
\end{align}
The effective action transformed under $\Lambda$ reads
\begin{align} \label{eq:Lorentz_effective_action} 
  \Gamma_\Lambda[A_\Lambda,\bar{\psi}_\Lambda,\psi_\Lambda]
  = \ldots 
  + \int\!\rd^4 x \!\int\!\rd^4 y \!\int\!\rd^4 z \,
  \Lambda^{\mu}_{\mwn\nu} A^\nu(x) 
  \bar{\psi}(y) S^{-1}(\Lambda)
  \Gamma_{\Lambda,\mu}^{\gamma\bar{\ell}\ell}(x_\Lambda,y_\Lambda,z_\Lambda)
  S(\Lambda)\psi(z),
\end{align}
where we used that the volume elements are invariant under $\Lambda$.
Comparing $\Gamma_\Lambda[A_\Lambda,\bar{\psi}_\Lambda,\psi_\Lambda]$ with Eq.~(\ref{eq:effective_action}), we find that, for Eq.~(\ref{eq:linear_transformed_action}) to be satisfied, the $\gamma\bar{\ell}\ell$ vertex function in momentum space transforms as
\begin{align} \label{eq:Lorentz_vertex}
  \Gamma_\mu^{\gamma\bar{\ell}\ell}(k,\bar{p},p)
  \xlongrightarrow{\Lambda} 
  \Gamma_{\Lambda,\mu}^{\gamma\bar{\ell}\ell}(k_\Lambda,\bar{p}_\Lambda,p_\Lambda)
  = \Lambda^{\mwm\nu}_{\mu} 
  S(\Lambda)
  \Gamma_\nu^{\gamma\bar{\ell}\ell}(k,\bar{p},p)
  S^{-1}(\Lambda).
\end{align}

To prove that the indices $\alpha$ and $\beta$ in Eq.~(\ref{eq:vertex_decomposition}) correspond to Lorentz indices, we notice that the transformed vertex function $\Gamma_{\Lambda,\mu}^{\gamma\bar{\ell}\ell}$ is also a $4\!\times\!4$ matrix with one open Lorentz index and, therefore, it can also be expressed as a linear combination of the matrices in $\mc{B}$, see Eq.~(\ref{eq:Dirac_basis}).
Thus,
\begin{align} 
  \Gamma_{\Lambda,\mu}^{\gamma\bar{\ell}\ell}(k_{\Lambda},\bar{p}_{\Lambda},p_{\Lambda})
  =&\; a_{\Lambda,\mu}(k_{\Lambda},\bar{p}_{\Lambda},p_{\Lambda})\mbb{1}_4
  + a_{5,\Lambda,\mu}(k_{\Lambda},\bar{p}_{\Lambda},p_{\Lambda})\gamma_5
  + b_{\Lambda,\mu\alpha}(k_{\Lambda},\bar{p}_{\Lambda},p_{\Lambda})\gamma^\alpha
  \notag \\
  &+ b_{5,\Lambda,\mu\alpha}(k_{\Lambda},\bar{p}_{\Lambda},p_{\Lambda})\gamma^\alpha\gamma_5
  + \frac{1}{2}
  c_{\Lambda,\mu\alpha\beta}(k_{\Lambda},\bar{p}_{\Lambda},p_{\Lambda})
  \sigma^{\alpha\beta}.
\end{align} 
On the other hand, we have 
\begin{align} \label{eq:Lorentz_vertex_2}
  \Gamma_{\Lambda,\mu}^{\gamma\bar{\ell}\ell}(k_{\Lambda},\bar{p}_{\Lambda},p_{\Lambda})
  =&\;\Lambda^{\mwm\nu}_{\mu} 
  S(\Lambda)
  \Gamma_\nu^{\gamma\bar{\ell}\ell}(k,\bar{p},p)
  S^{-1}(\Lambda)
  \notag \\
  =&\; \Lambda^{\mwm\nu}_{\mu}a_\nu(k,\bar{p},p)\mbb{1}_4
  + \Lambda^{\mwm\nu}_{\mu}a_{5,\nu}(k,\bar{p},p)\gamma_5
  + \Lambda^{\mwm\nu}_{\mu}\Lambda^{\mwm\alpha}_{\rho}
    b_{\nu\alpha}(k,\bar{p},p)\gamma^\rho
  \notag \\
  &+ \Lambda^{\mwm\nu}_{\mu}\Lambda^{\mwm\alpha}_{\rho}
    b_{5,\nu\alpha}(k,\bar{p},p)\gamma^\rho\gamma_5
  + \frac{1}{2}
  \Lambda^{\mwm\nu}_{\mu}\Lambda^{\mwm\alpha}_{\rho}\Lambda^{\mwm\beta}_{\sigma}
  c_{\nu\alpha\beta}(k,\bar{p},p)\sigma^{\rho\sigma},
\end{align}
which is obtained by directly evaluating Eq.~(\ref{eq:Lorentz_vertex}) with $\Gamma_{\mu}^{\gamma\bar{\ell}\ell}$ expressed as in Eq.~(\ref{eq:vertex_decomposition}) and using Eq.~(\ref{eq:condition_S}).
This implies
\begin{align} \label{eq:f_prime_coeff}
  a_{\Lambda,\mu}(k_{\Lambda},\bar{p}_{\Lambda},p_{\Lambda})
  &= \frac{1}{4}
  \mr{Tr}\big[
  \Gamma_{\Lambda,\mu}^{\gamma\bar{\ell}\ell}(k_{\Lambda},\bar{p}_{\Lambda},p_{\Lambda})
  \mbb{1}_4\big]
  = \Lambda^{\mwn\nu}_{\mu}a_\nu(k,\bar{p},p),
  \notag \\
  a_{5,\Lambda,\mu}(k_{\Lambda},\bar{p}_{\Lambda},p_{\Lambda})
  &= \frac{1}{4}
  \mr{Tr}\big[
  \Gamma_{\Lambda,\mu}^{\gamma\bar{\ell}\ell}(k_{\Lambda},\bar{p}_{\Lambda},p_{\Lambda})
  \gamma_5\big]
  = \Lambda^{\mwn\nu}_{\mu}a_{5,\nu}(k,\bar{p},p),
  \notag \\
  b_{\Lambda,\mu\alpha}(k_{\Lambda},\bar{p}_{\Lambda},p_{\Lambda})
  &= \frac{1}{4}
  \mr{Tr}\big[
  \Gamma_{\Lambda,\mu}^{\gamma\bar{\ell}\ell}(k_{\Lambda},\bar{p}_{\Lambda},p_{\Lambda})
  \gamma_\alpha\big]
  = \Lambda^{\mwn\nu}_{\mu}\Lambda^{\mwn\rho}_{\alpha}
  b_{\nu\rho}(k,\bar{p},p),
  \notag \\
  b_{5,\Lambda,\mu\alpha}(k_{\Lambda},\bar{p}_{\Lambda},p_{\Lambda})
  &= -\frac{1}{4}
  \mr{Tr}\big[
  \Gamma_{\Lambda,\mu}^{\gamma\bar{\ell}\ell}(k_{\Lambda},\bar{p}_{\Lambda},p_{\Lambda})
  \gamma_\alpha\gamma_5\big]
  = \Lambda^{\mwn\nu}_{\mu}\Lambda^{\mwn\rho}_{\alpha}
  b_{5,\nu\rho}(k,\bar{p},p),
  \notag \\
  c_{\Lambda,\mu\alpha\beta}(k_{\Lambda},\bar{p}_{\Lambda},p_{\Lambda})
  &=\frac{1}{4}
  \mr{Tr}\big[
  \Gamma_{\Lambda,\mu}^{\gamma\bar{\ell}\ell}(k_{\Lambda},\bar{p}_{\Lambda},p_{\Lambda})
  \sigma_{\alpha\beta}\big]
  =\Lambda^{\mwn\nu}_{\mu}
  \Lambda^{\mwn\rho}_{\alpha}\Lambda^{\mwn\sigma}_{\beta}
  c_{\nu\rho\sigma}(k,\bar{p},p),
\end{align} 
showing that under special Lorentz transformations the coefficients $a_\mu$ and $a_{5,\mu}$ transform as rank-$1$ tensors, the coefficients $b_{\mu\alpha}$ and $b_{5,\mu\alpha}$ transform as components of rank-$2$ tensors, and the coefficients $c_{\mu\alpha\beta}$ transform as components of a rank-$3$ tensor antisymmetric under $\alpha\leftrightarrow\beta$.
Consequently, the indices $\alpha$ and $\beta$, which denote different coefficients, correspond to Lorentz indices, as is $\mu$.

\subsection*{Parity}

Parity $\mc{P}$ is the linear discrete transformation that inverts spatial orientation, \ie
\begin{align} \label{eq:parity_x}
  x^\mu = (x^0, x^k) 
  \xlongrightarrow{\mc{P}} 
  x_\mc{P}^\mu = \tilde{x}^{\mu} \equiv  (x^0, -x^k).
\end{align}
The fields transform as
\begin{align} \label{eq:parity_fields}
  \psi(x) 
  &\xlongrightarrow{\mc{P}} 
  \psi_\mc{P}(\tilde{x}) 
  = \xi_{\mc{P},\psi} P\psi(x),
  \notag \\
  \bar{\psi}(x)
  &\xlongrightarrow{\mc{P}} 
  \bar{\psi}_\mc{P}(\tilde{x}) 
  = \xi_{\mc{P},\psi}^* \bar{\psi}(x)\gamma_0P^\dagger\gamma_0,
  \notag \\
  A^\mu(x) 
  &\xlongrightarrow{\mc{P}} 
  A^\mu_\mc{P}(\tilde{x}) 
  = \xi_{\mc{P},A}\tilde{A}^\mu(x),
\end{align}
where the coefficients $\xi_{\mc{P},A}$ and $\xi_{\mc{P},\psi}$ refer to the intrinsic parity of the fields. 
These coefficients fulfil $|\xi_{\mc{P},\psi}| = 1$ and $\xi_{\mc{P},A} = 1$, so that parity is preserved in QED.
Furthermore, $P$ stands for a unitary $4\!\times\!4$ matrix that fulfils the following property,
\begin{align} \label{eq:condition_P}
  P\tilde{\gamma}^\mu P^\dagger = \gamma^\mu,
\end{align}
where  $\tilde{\gamma}^\mu = \big(\gamma^0 , -\gamma^k\big)$. 
This, in particular, implies
\begin{align}
  P\mbb{1}_4P^\dagger &= \mbb{1}_4,
  \notag \\
  P\gamma_5P^\dagger  &= -\gamma_5,
  \notag \\
  P\tilde{\sigma}^{\mu\nu}P^\dagger &\equiv 
  P \frac{\ri}{2}[\tilde{\gamma}^\mu,\tilde{\gamma}^\nu] P^\dagger
  = \sigma^{\mu\nu}.
\end{align}
The effective action transformed under $\mc{P}$ reads
\begin{align} \label{eq:Parity_effective_action} 
  \Gamma_\mc{P}[A_\mc{P},\bar{\psi}_\mc{P},\psi_\mc{P}]
  = \ldots 
  + \int\!\rd^4 x \!\int\!\rd^4 y \!\int\!\rd^4 z \,
  \tilde{A}^\mu(x) 
  \bar{\psi}(y) P^\dagger
  \Gamma_{\mc{P},\mu}^{\gamma\bar{\ell}\ell}(\tilde{x},\tilde{y},\tilde{z})
  P\psi(z),
\end{align}
where we used that the volume elements are invariant under $\mc{P}$.
To find the relation between $\Gamma_\mu^{\gamma\bar{\ell}\ell}(x,y,z)$ with its transformed counterpart $\Gamma_{\mc{P},\mu}^{\gamma\bar{\ell}\ell}(\tilde{x},\tilde{y},\tilde{z})$, we
recall Eq.~(\ref{eq:linear_transformed_action}) and compare Eq.~(\ref{eq:Parity_effective_action}) with Eq.~(\ref{eq:effective_action}).
In momentum space, this yields
\begin{align} \label{eq:parity_vertex}
  \Gamma_\mu^{\gamma\bar{\ell}\ell}(k,\bar{p},p)
  \xlongrightarrow{\mc{P}} 
  \Gamma_{\mc{P},\mu}^{\gamma\bar{\ell}\ell}(\tilde{k},\tilde{\bar{p}},\tilde{p})
  = P\tilde{\Gamma}_\mu^{\gamma\bar{\ell}\ell}(k,\bar{p},p)P^\dagger,
\end{align}
with $\tilde{\Gamma}^{\gamma\bar{\ell}\ell}_\mu = \big(\Gamma^{\gamma\bar{\ell}\ell}_0 , -\Gamma^{\gamma\bar{\ell}\ell}_k\big)$
and 
$\tilde{q}^\mu = (q^0,-q^k)$ for any $4$-momentum $q$.

If parity is preserved in the $\gamma\bar{\ell}\ell$ interaction (as in pure QED), $\Gamma_\mu^{\gamma\bar{\ell}\ell}(k,\bar{p},p)$ fulfils
\begin{align} \label{eq:parity_inv}
  \Gamma_{\mc{P},\mu}^{\gamma\bar{\ell}\ell}(k, \bar{p}, p) 
  = \Gamma_\mu^{\gamma\bar{\ell}\ell}(k,\bar{p},p).
\end{align}
Using Eq.~(\ref{eq:all_vertex_function_app}) to calculate $\Gamma_{\mc{P},\mu}^{\gamma\bar{\ell}\ell}(k, \bar{p}, p)$ via Eq.~(\ref{eq:parity_vertex}), Eq.~(\ref{eq:parity_inv}) yields the following constraints on the formfactors,
\begin{align} \label{eq:P_constraint}
  &g_i(k^2, \bar{p}^2, p^2) = 0,
  & \mr{for\;} i = 2,4,6,8,10,12,14,16,18,20,22,24,
\end{align}
showing that the sources of parity violation are exactly the tensor structures with a $\gamma_5$ insertion.

\subsection*{Charge conjugation}

Charge conjugation $\mc{C}$ does not affect the Minkowski coordinates. 
Instead, it interchanges particles and antiparticles.
Charge conjugation is implemented via a linear transformation such that the fields transform as
\begin{align} \label{eq:charge_fields}
  \psi(x) 
  &\xlongrightarrow{\mc{C}} 
  \psi_\mc{C}(x) 
  = \xi_{\mc{C},\psi}C\bar{\psi}^\mr{T}(x),
  \notag \\
  \bar{\psi}(x) 
  &\xlongrightarrow{\mc{C}} 
  \bar{\psi}_\mc{C}(x)
  = -\xi^*_{\mc{C},\psi}\psi^\mr{T}(x)C^\dagger,
  \notag \\
  A^\mu(x) 
  &\xlongrightarrow{\mc{C}} 
  A^\mu_\mc{C}(x) 
  = \xi_{\mc{C},A}A^\mu(x),
\end{align}
where $\xi_{A,\mc{C}}$ and $\xi_{\psi,\mc{C}}$ indicate the intrinsic charge parity of the fields.
These coefficients satisfy $|\xi_{\mc{C},\psi}| = 1$ and $\xi_{\mc{C},A} = -1$, so that charge conjugation is preserved in QED.
Furthermore, the matrix $C$ has the following properties,
\begin{align} \label{eq:condition_C}
  &C\gamma_\mu^\mr{T}C^\dagger = -\gamma_\mu,  
  &
  &C^\dagger = C^{-1} = - C^*, 
  &
  &C^\mr{T} = -C.
\end{align}
The effective action transformed under $\mc{C}$ is given by 
\begin{align} \label{eq:charge_effective_action}
  \Gamma_\mc{C}[A_\mc{C},\bar{\psi}_\mc{C},\psi_\mc{C}]
  = \ldots 
  + \int\!\rd^4 x \!\int\!\rd^4 y \!\int\!\rd^4 z \, 
  A^\mu(x) 
  \bar{\psi}(y) C
  \big[-\Gamma_{\mc{C},\mu}^{\gamma\bar{\ell}\ell}(x,z,y)\big]^\mr{T}
  C^\dagger\psi(z),
\end{align}
where we made use of the following identity for Grassmann fields 
\begin{align} \label{eq:prop_grassmann}
  \psi^\mr{T}(x) M \bar{\psi}^\mr{T}(y)
  = \psi_a(x) M_{ab} \bar{\psi}_b(y)
  = \psi_a(x) M_{ba}^\mr{T} \bar{\psi}_b(y)
  = -\bar{\psi}(y) M^\mr{T} \psi(x),
\end{align}
with $M$ a general $4\!\times\!4$ matrix.
Furthermore, we renamed the integration variables according to $y\leftrightarrow z$, showing that, effectively, the arguments $y$, $z$ exchange roles in the vertex function.
By comparing Eq.~(\ref{eq:charge_effective_action}) with Eq.~(\ref{eq:effective_action}), in momentum space we find that
\begin{align} \label{eq:charge_vertex}
  \Gamma_\mu^{\gamma\bar{\ell}\ell}(k,\bar{p},p)
  \xlongrightarrow{\mc{C}} 
  \Gamma_{\mc{C},\mu}^{\gamma\bar{\ell}\ell}(k,\bar{p},p)
  = -C\big[\Gamma_\mu^{\gamma\bar{\ell}\ell}(k,p,\bar{p})\big]^\mr{T}C^\dagger,
\end{align}
such that Eq.~(\ref{eq:linear_transformed_action}) is satisfied.

If charge conjugation is preserved in the $\gamma\bar{\ell}\ell$ interaction (as in pure QED), $\Gamma_\mu^{\gamma\bar{\ell}\ell}(k,\bar{p},p)$ fulfils
\begin{align} \label{eq:charge_inv}
  \Gamma_{\mc{C},\mu}^{\gamma\bar{\ell}\ell}(k, \bar{p}, p) 
  = \Gamma_\mu^{\gamma\bar{\ell}\ell}(k,\bar{p},p).
\end{align}
Using Eq.~(\ref{eq:condition_C}) and its consequences, such as
\begin{align}
  C\gamma_5^\mr{T}C^\dagger 
  &= \gamma_5,
  \notag \\
  C\sigma_{\mu\nu}^\mr{T}C^\dagger 
  &= -\sigma_{\mu\nu},
  \notag \\
  C\big[\Lambda_+(p)A\big]^\mr{T}C^\dagger 
  &= C A^\mr{T}\Lambda_+(p)^\mr{T} C^\dagger
  = C A^\mr{T}C^\dagger \Lambda_-(p),
  \notag \\
  C\big[A\,\Lambda_-(p)\big]^\mr{T}C^\dagger 
  &= C \Lambda_-(p)^\mr{T}A^\mr{T}C^\dagger
  = \Lambda_+(p) C A^\mr{T}C^\dagger ,
\end{align}
with $A$ some $4\times4$ matrix, condition~(\ref{eq:charge_inv}) yields the following constraints on the formfactors of Eq.~(\ref{eq:all_vertex_function_app}),
\begin{align} \label{eq:C_constraints}
  g_{i}(k^2,\bar{p}^2,p^2) &= g_{i}(k^2,p^2,\bar{p}^2), 
  &&\mr{for\;} i = 1,3,4,7,10,11,12,17,18,19,21,22,
  \notag \\
  g_{i}(k^2,\bar{p}^2,p^2) &= -g_{i}(k^2,p^2,\bar{p}^2), 
  &&\mr{for\;} i = 2,5,6,8,9,13,14,15,16,20,23,24.
\end{align}
Thus, in the case where the lepton and the antilepton are on-shell, \ie $p^2=\bar{p}^2=m^2$, the tensor structures associated with coefficients $g_i$, $i=2,5,6$, are sources of $\mc{C}$ violation. 
Note that the tensor structures associated with coefficients $g_i$, $i>6$, do not contribute to physical amplitudes in this case.

\subsection*{$\boldsymbol{\mc{CP}}$}

The $\mc{CP}$ transformation is a combination of parity $\mc{P}$ and charge conjugation $\mc{C}$.
Thus, the transformed vertex function under $\mc{CP}$ can be obtained by first applying $\mc{P}$ and afterwards $\mc{C}$ (or vice versa), which yields
\begin{align} \label{eq:CP_vertex}
  \Gamma_\mu^{\gamma\bar{\ell}\ell}(k,\bar{p},p)
  \xlongrightarrow{\mc{CP}} 
  \Gamma_{\mc{CP},\mu}^{\gamma\bar{\ell}\ell}(\widetilde{k},\widetilde{\bar{p}},\widetilde{p})
  = -P C \Big[\widetilde{\Gamma}_\mu^{\gamma\bar{\ell}\ell}(k,p,\bar{p})\Big]^\mr{T}C^\dagger P^\dagger.
\end{align}

If the $\gamma\bar{\ell}\ell$ interaction preserves $\mc{CP}$ (as in pure QED), then
\begin{align} \label{eq:CP_inv}
  \Gamma_{\mc{CP},\mu}^{\gamma\bar{\ell}\ell}(k,\bar{p},p) 
  = \Gamma_\mu^{\gamma\bar{\ell}\ell}(k,\bar{p},p),
\end{align}
which yields
\begin{align} \label{eq:CP_constraints}
  g_{i}(k^2,\bar{p}^2,p^2) &= g_{i}(k^2,p^2,\bar{p}^2), 
  &&\mr{for\;} i = 1,2,3,6,7,8,11,14,16,17,19,20,21,24,
  \notag \\
  g_{i}(k^2,\bar{p}^2,p^2) &= -g_{i}(k^2,p^2,\bar{p}^2), 
  &&\mr{for\;} i = 4,5,9,10,12,13,15,18,22,23.
\end{align}
Therefore, for an on-shell lepton and an on-shell antilepton, the tensor structures associated with coefficients $g_4$ and $g_5$ are sources of $\mc{CP}$ violation, and the tensor structures associated with coefficients $g_i$, $i>6$, do not contribute to amplitudes.

\subsection*{$\boldsymbol{\mc{CPT}}$}

The $\mc{CPT}$ transformation is a combination of time reversal $\mc{T}$ and $\mc{CP}$.
As $\mc{T}$ is an antilinear operation, $\mc{CPT}$ is antilinear too.
Since $\mc{P}$ changes the spatial orientation of Minkowski coordinates and $\mc{T}$ inverts time direction,
Minkowski coordinates transforms under $\mc{CPT}$ as 
\begin{align}
  x^\mu   
  \xlongrightarrow{\mc{CPT}} 
  x_\mc{CPT}^\mu = -x^{\mu}.
\end{align}
Moreover, the fields transform under $\mc{CPT}$ as
\begin{align} \label{eq:CPT_fields}
  \psi(x) 
  &\xlongrightarrow{\mc{CPT}} 
  \psi_\mc{CPT}(-x) 
  = \xi_{\mc{CPT},\psi}\gamma_5\psi(x),
  \notag \\
  \bar{\psi}(x) 
  &\xlongrightarrow{\mc{CPT}} 
  \bar{\psi}_\mc{CPT}(-x)
  = -\xi_{\mc{CPT},\psi}^*\bar{\psi}(x)\gamma_5,
  \notag \\
  A^\mu(x) 
  &\xlongrightarrow{\mc{CPT}} 
  A^\mu_{\mc{CPT}}(-x) 
  = -\xi_{\mc{CPT},A}A^\mu(x),
\end{align}
where $\xi_{A,\mc{CPT}}$ and $\xi_{\psi,\mc{CPT}}$ indicate the intrinsic $\mc{CPT}$ parity of the fields.
These coefficients satisfy $|\xi_{\mc{CPT},\psi}| = 1$ and $\xi_{\mc{CPT},A} = 1$, so that $\mc{CPT}$ is preserved in QED.
The effective action transformed under $\mc{CPT}$ is given by 
\begin{align} \label{eq:CPT_effective_action}
  \Gamma_\mc{CPT}[A_\mc{CPT},\bar{\psi}_\mc{CPT},\psi_\mc{CPT}]
  = \ldots 
  +\! \int\!\!\rd^4 x \!\!\int\!\!\rd^4 y \!\!\int\!\!\rd^4 z \,
  A^\mu(x) 
  \bar{\psi}(y) \gamma_5
  \Gamma_{\mc{CPT},\mu}^{\gamma\bar{\ell}\ell}(-x,-y,-z)
  \gamma_5\psi(z),
\end{align}
where we used that the volume elements are invariant under $\mc{CPT}$.

Since the $\mc{CPT}$ transformation involves time reversal, in the $\mc{CPT}$-transformed theory particles and antiparticles decay backward in time, meaning that, for consistency, the $+\ri\epsilon$ prescription in Feynman propagators must be $-\ri\epsilon$ for $\mc{CPT}$-transformed propagators, and accordingly that the absorptive part arising from loop integrals change sign with respect to the original theory.
Consequently, the effective action of the $\mc{CPT}$-transformed theory does not correspond to the effective action of the original theory, but to its complex conjugate, in line with the fact that the $\mc{CPT}$ operation is antilinear, \ie
\begin{align} \label{eq:CPT_transformed_action}
  \Gamma_\mc{CPT}[A_\mc{CPT},\bar{\psi}_\mc{CPT},\psi_\mc{CPT}] = \Gamma^*[A,\bar{\psi},\psi],
\end{align}
with 
\begin{align} \label{eq:conjugate_effective_action}
  \Gamma^*[A,\bar{\psi},\psi]  &= \ldots 
  + \int\!\rd^4 x \!\int\!\rd^4 y \!\int\!\rd^4 z \,
  {A^\mu}^*(x) 
  \big[\bar{\psi}(y) 
  \Gamma_\mu^{\gamma\bar{\ell}\ell}(x,y,z)
  \psi(z)\big]^*
  \notag \\
  &= \ldots 
  + \int\!\rd^4 x \!\int\!\rd^4 y \!\int\!\rd^4 z \,
  A^\mu(x) 
  \bar{\psi}(y) 
  \gamma_0\big[-\Gamma_\mu^{\gamma\bar{\ell}\ell}(-x,-z,-y)\big]^\dagger \gamma_0
  \psi(z),
\end{align}
where a minus sign arises from the anticommutation of the Grassmann fields and the integration variables $y$, $z$ have been interchanged in the second equation.

By comparing Eq.~(\ref{eq:CPT_effective_action}) with Eq.~(\ref{eq:conjugate_effective_action}), we find that
\begin{align} \label{eq:CPT_vertex}
  \Gamma_\mu^{\gamma\bar{\ell}\ell}(x,y,z)
  \xlongrightarrow{\mc{CPT}} 
  \Gamma_{\mc{CPT},\mu}^{\gamma\bar{\ell}\ell}(x,y,z)
  = -\gamma_5\gamma_0\big[\Gamma_\mu^{\gamma\bar{\ell}\ell}(-x,-z,-y)\big]^\dagger \gamma_0\gamma_5 ,
\end{align}
such that Eq.~(\ref{eq:CPT_transformed_action}) is satisfied, which transforms to momentum space as
\begin{align} \label{eq:CPT_inv}
  \Gamma_{\mc{CPT},\mu}^{\gamma\bar{\ell}\ell}(k, \bar{p}, p) 
  = 
  - \gamma_5\gamma_0
  \big[\Gamma_{\mu}^{\gamma\bar{\ell}\ell}(k, p, \bar{p}) \big]^\dagger
  \gamma_0\gamma_5.
\end{align}
According to the $\mc{CPT}$ theorem (see \eg Ref.~\cite{Itzykson:1980rh,Schwartz_2013}), any relativistic local unitary field theory is invariant under $\mc{CPT}$. 
In particular, this means that $\mc{CPT}$ is preserved in the $\gamma\bar{\ell}\ell$ interaction and, therefore,
\begin{align} \label{eq:CPT_inv}
  &\Gamma_{\mc{CPT},\mu}^{\gamma\bar{\ell}\ell}(x, y, z) 
  = \Gamma_\mu^{\gamma\bar{\ell}\ell}(x,y,z)\Big|_{\ri\epsilon\to-\ri\epsilon},
  &
  &
  \Gamma_{\mc{CPT},\mu}^{\gamma\bar{\ell}\ell}(k, \bar{p}, p) 
  = \Gamma_\mu^{\gamma\bar{\ell}\ell}(k,\bar{p},p)\Big|_{\ri\epsilon\to-\ri\epsilon},
\end{align}
where ``$\ri\epsilon\to-\ri\epsilon$'' indicates the reversed time flow obtained by inverting the sign of Feynman's $\ri\epsilon$ prescription in propagators.
This yields the following constraints on the formfactors of Eq.~(\ref{eq:all_vertex_function_app}),
\begin{align} \label{eq:CPT_constraints}
  g_{i}(k^2,\bar{p}^2,p^2) &= g_{i}^*(k^2,p^2,\bar{p}^2)\Big|_{\ri\epsilon\to-\ri\epsilon},
  &
  &\mr{for\;} i=1,\ldots,24.
\end{align}
For kinematical configurations below or at physical thresholds, \ie
\begin{align} \label{eq:threshold}
  \lambda(k^2,\bar{p}^2,p^2) = (k^2-\bar{p}^2-p^2)^2 - 4\bar{p}^2p^2 \leq 0,
\end{align}
loop corrections do not generate absorptive parts, so that the inversion of the $\ri\epsilon$ terms does not have any effect and, for $p^2=\bar{p}^2$, the formfactors $g_i$ are real quantities.
Moreover, using Eq.~(\ref{eq:CPT_constraints}), the constraints~(\ref{eq:CP_constraints}) obtained for $\mc{CP}$-preserving theories can be rewritten as
\begin{align} \label{eq:T_constraints}
  g_{i}(k^2,\bar{p}^2,p^2) &= g_{i}^*(k^2,\bar{p}^2,p^2)\Big|_{\ri\epsilon\to-\ri\epsilon},
  &&\mr{for\;} i = 1,2,3,6,7,8,11,14,16,17,19,20,21,24,
  \notag \\
  g_{i}(k^2,\bar{p}^2,p^2) &= -g_{i}^*(k^2,\bar{p}^2,p^2)\Big|_{\ri\epsilon\to-\ri\epsilon}, 
  &&\mr{for\;} i = 4,5,9,10,12,13,15,18,22,23.
\end{align}
Below or at physical threshold, the first constraint implies that for $i =$ 1, 2, 3, 6, 7, 8, 11, 14, 16, 17, 19, 20, 21, 24 the formfactor $g_i$ are real quantities, and the second constraint implies that the other formfactors must vanish.
Note that, since $\mc{CPT}$ is preserved, an interaction that preserves $\mc{CP}$ also preserves $\mc{T}$.

\section{Analytical expressions for the helicity amplitudes}
\label{app:analytical_ME}


In this section, we provide the analytical expressions for 
\begin{align}
  \M^{a_\tau}(\lambda_1, \lambda_2, \sigma, \bar{\sigma})
  = \M^{a_\tau}_t(\lambda_1, \lambda_2, \sigma, \bar{\sigma})
  + \M^{a_\tau}_u(\lambda_1, \lambda_2, \sigma, \bar{\sigma}), 
\end{align}
where $\lambda_i$ indicates the polarization of the $i$-th initial-state photon, and $\sigma$ and $\bar{\sigma}$ stand for the helicities of the final-state $\tau^-$- and $\tau^+$-leptons, respectively.
The matrix elements are provided within the spinor-helicity formalism, following the notation and conventions of Ref.~\cite{Dittmaier:1998nn}. 
In particular, we closely follow Sec.~5.1 there.
The contributions $M_{t/u}^{a_\tau}$ correspond to the $t$- and $u$-channel tree-level diagrams shown in Fig.~\ref{fig:aa_to_tautau}.

\subsection*{Notation}

The wave functions of the initial-state photons read
\begin{align}
  &\varepsilon_{i,+}^{\dot{A}B}(k_i) = \frac{\sqrt{2}\,g_{i,+}^{\dot{A}}k_i^B}{\spprod{g_{i,+} k_i}^*}, 
  &
  &\varepsilon_{i,-}^{\dot{A}B}(k_i) = \frac{\sqrt{2}\,k_i^{\dot{A}}g_{i,-}^{B}}{\spprod{g_{i,-} k_i}},  
  &
  &i = 1,2,
\end{align}
where the gauge spinors $g_{i,\pm}^A$ are fixed for both polarizations to 
\begin{align}
  g_{i,A}  = P_{\tau,A\dot{B}}k_i^{\dot{B}},
\end{align}
with $k_{i,A}$ the momentum spinor associated the $i$-th photon 
and $P_{\tau,A\dot{B}}$ the momentum matrix for $p_\tau$.
The wave functions of the final-state $\tau$-leptons are expressed as
\begin{align} \label{eq:Psi_p}
 \overline{\Psi}^{(+)}_{p_\tau,i} &=
  \begin{pmatrix}
    \psi^{A}, & \phi_{\dot{A}} 
  \end{pmatrix},
  &
  \Psi^{(-)}_{\bar{p}_\tau,i} &=
  \begin{pmatrix}
    \bar{\phi}_{A} \\ \bar{\psi}^{\dot{A}}
  \end{pmatrix}.
\end{align}
Note that, while $\overline{\Psi} = \Psi^\dagger\gamma^0$ denotes the Dirac adjoint of $\Psi$, the overbar on the Weyl spinors $\bar{\psi}$ and $\bar{\phi}$ indicates association with the $\tau^+$-lepton rather than a Dirac adjoint.
The Weyl spinors are given by
\begin{align}
  (\phi,\psi) &=
  \begin{cases}
    (\kappa_1,-\kappa_2)     \;\;\; \mr{for} \; i=1 \;(\sigma = +), \\
    (\kappa_2,\kappa_1)  \mwm\;\;\; \mr{for} \; i=2 \;(\sigma = -),
  \end{cases}
  &
  (\bar{\phi},\bar{\psi})& =
  \begin{cases}
    (\bar{\kappa}_1,\bar{\kappa}_2)   \mwm\;\;\; \mr{for} \;i=1 \; (\bar{\sigma} = -), \\
    (-\bar{\kappa}_2,\bar{\kappa}_1)      \;\;\; \mr{for} \;i=2 \; (\bar{\sigma} = +).
  \end{cases}
\end{align}
Moreover, the QED Feynman rule for the $\gamma\bar{\ell}\ell$ vertex reads
\begin{align} \label{eq:FR_all_LO}
    \raisebox{-23pt}{\includegraphics[width=0.22\textwidth]{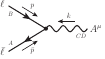}}
    \qquad 
    \ri e \gamma^\mu
     \longrightarrow  
    \ri e 
    \begin{pmatrix}
      0 &  \delta_{\dot{B}}^{\dot{C}}\delta_A^D \\
     \epsilon^{\dot{A}\dot{C}}\epsilon^{BD} & 0
    \end{pmatrix},
\end{align}
while for the $\gamma\bar{\ell}\ell$ vertex with an insertion of the Lorentz structure associated with $a_\ell$ it is 
\begin{align} \label{eq:FR_all_a_l}
    &\raisebox{-23pt}{\includegraphics[width=0.22\textwidth]{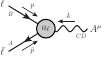}}
    &
    &\ri e a_\ell \frac{\ri\sigma^{\mu\nu}k_{\nu}}{2m}
     \longrightarrow  
    \ri e \frac{a_\ell}{4m}
    \begin{pmatrix}
      -2K_{A}^{\dot{C}}\epsilon^{BD} - \delta_A^B K^{\dot{C}D} & 0 \\
      0 & 2\delta_{\dot{B}}^{\dot{C}}K^{\dot{A}D} - \delta_{\dot{B}}^{\dot{A}} K^{\dot{C}D}
    \end{pmatrix}\!.
\end{align}
The remaining Feynman rules and all needed definitions can be found in Ref.~\cite{Dittmaier:1998nn}.

\subsection*{Matrix elements}

The tree-level QED matrix element $\M^{(0)}_\mr{P}(\lambda_1,\lambda_2,\sigma,\bar{\sigma})$ of $\gamma\gamma\to\tau^+\tau^-$, based on the above conventions, can be found in Sec.~5.1 of Ref.~\cite{Dittmaier:1998nn}.
The matrix elements $\M^{a_\tau}_t$, comprising the linearized effect of inserting the sum of Eq.~(\ref{eq:FR_all_LO}) and~(\ref{eq:FR_all_a_l}) as $\gamma\bar{\tau}\tau$ vertex, can be expressed for different polarizations as
\begin{align}
  \M^{a_\tau}_t(+,+,\sigma,\bar{\sigma})
  =&\; a_\tau \frac{ \pi\alpha}{m_\tau (k_1\cdot p_\tau)(k_2\cdot p_\tau)}
  \spprod{k_1 k_2}\spprod{\psi k_1}
  \Big[
  \spprod{\bar{\phi}k_2}\Big(m_\tau^2 + 2(k_2 \cdot p_\tau)\Big)
  \notag \\
  &- m_\tau\Big(
  \spprod{\phi k_2}\spprod{\phi\bar{\psi}}^* 
  + \spprod{\psi k_2}\spprod{\psi\bar{\psi}}^* 
  \Big)\Big],
  \notag \\
  \M^{a_\tau}_t(+,-,\sigma,\bar{\sigma})
  =&\; -a_\tau \frac{ \pi\alpha}{m_\tau (k_1\cdot p_\tau)(k_2\cdot p_\tau)}
  \spprod{k_2 P_\tau k_1}\spprod{\psi k_1}
  \Big(
  \spprod{\phi\bar{\phi}}\spprod{\phi k_2}^*
  + \spprod{\psi\bar{\phi}}\spprod{\psi k_2}^*
  \notag \\
  &+ m_\tau\spprod{\bar{\psi} k_2}^*\Big),
  \notag \\
  \M^{a_\tau}_t(-,+,\sigma,\bar{\sigma})
  =&\; a_\tau \frac{ \pi\alpha}{m_\tau (k_1\cdot p_\tau)(k_2\cdot p_\tau)}
  \spprod{k_1 P_\tau k_2}\spprod{\phi k_1}^*
  \Big(
  \spprod{\phi k_2}\spprod{\phi \bar{\psi}}^*
  + \spprod{\psi k_2}\spprod{\psi \bar{\psi}}^*
  \notag \\
  &- m_\tau\spprod{\bar{\phi} k_2}\Big),
  \notag \\
  \M^{a_\tau}_t(-,-,\sigma,\bar{\sigma})
  =&\; -a_\tau \frac{ \pi\alpha}{m_\tau (k_1\cdot p_\tau)(k_2\cdot p_\tau)}
  \spprod{k_1 k_2}^*\spprod{\phi k_1}^*
  \Big[
  \spprod{\bar{\psi}k_2}^*\Big(m_\tau^2 + 2(k_2 \cdot p_\tau)\Big)
  \notag \\
  &+ m_\tau\Big(
  \spprod{\phi \bar{\phi}}\spprod{\phi k_2}^* 
  + \spprod{\psi \bar{\phi}}\spprod{\psi k_2}^* 
  \Big)\Big],
\end{align}
where the spinors contractions 
\begin{align}
  \spprod{\phi\psi} 
  &= \phi_A \psi^A 
  = \phi_1\psi_2 - \phi_2\psi_1, 
  \notag \\
  \spprod{\phi\psi}^* 
  &= \phi_{\dot{A}}\psi^{\dot{A}} 
  = (\phi_1\psi_2 - \phi_2\psi_1)^*,
  \notag \\
  \spprod{k_i P_\tau k_j}
  &= k_{i,\dot{A}} P_\tau^{\dot{A}B} k_{j,B},
\end{align}
have been introduced to obtain compact expressions. 
The matrix elements for $u$-channel diagrams can be obtained using the crossing symmetry
\begin{align} \label{eq:ME_u_vertex}
  \M_{u}^{a_\tau}(\lambda_1, \lambda_2, \sigma, \bar{\sigma})
  &= \M_{t}^{a_\tau}(\lambda_2, \lambda_1, \sigma, \bar{\sigma})\Big|_{k_1\leftrightarrow k_2}.
\end{align}
The above expressions have been numerically validated against results obtained with the Mathematica libraries \FeynArts~\cite{Kublbeck:1990xc,Hahn:2000kx} and \FormCalc~\cite{Hahn:1998yk}.

\bibliographystyle{utphys.bst}
\bibliography{aa-tautau}

\end{document}

%% file: macros.tex
\def\EXP#1{{\ensuremath \times 10^{#1}}}
\newcommand{\LO}{\ensuremath{\text{LO}}}
\newcommand{\NLO}{\ensuremath{\text{NLO}}}
\newcommand{\BSM}{\ensuremath{\text{BSM}}}

\newcommand{\ri}{\mathrm i}
\newcommand{\rd}{\mathrm d}

\newcommand{\ie}{\emph{i.e.}\ }
\newcommand{\eg}{\emph{e.g.}\ }

\let\origfootnote\footnote
\renewcommand{\footnote}[1]{\kern.06em\origfootnote{#1}}
\newcommand{\punctfootnote}[1]{\kern-.06em\origfootnote{#1}}

\def\be{\begin{equation}}
\def\ee{\end{equation}}

\newcommand{\PH}{\ensuremath{\text{H}}\xspace}

\newcommand{\Pe}{\ensuremath{\text{e}}\xspace}
\newcommand{\Pb}{\ensuremath{\text{b}}\xspace}

\newcommand{\Pt}{\ensuremath{\text{t}}\xspace}

\newcommand{\Pc}{\ensuremath{\text{c}}\xspace}

\newcommand{\PW}{\ensuremath{\text{W}}\xspace}
\newcommand{\PZ}{\ensuremath{\text{Z}}\xspace}

\newcommand{\ME}{\ensuremath{m_\Pe}\xspace}
\newcommand{\MM}{\ensuremath{m_{\mu}}\xspace}
\newcommand{\ML}{\ensuremath{m_{\tau}}\xspace}
\newcommand{\Mt}{\ensuremath{m_\Pt}\xspace}
\newcommand{\MH}{\ensuremath{M_\PH}\xspace}
\newcommand{\MWOS}{\ensuremath{M_\PW^\text{OS}}\xspace}
\newcommand{\MW}{\ensuremath{M_\PW}\xspace}
\newcommand{\MZOS}{\ensuremath{M_\PZ^\text{OS}}\xspace}
\newcommand{\MZ}{\ensuremath{M_\PZ}\xspace}
\newcommand{\Mb}{\ensuremath{m_\Pb}\xspace}
\newcommand{\Mc}{\ensuremath{m_\Pc}\xspace}

\newcommand{\GZOS}{\ensuremath{\Gamma_\PZ^\text{OS}}\xspace}

\newcommand{\GWOS}{\ensuremath{\Gamma_\PW^\text{OS}}\xspace}

\newcommand{\keV}{\ensuremath{\,\text{keV}}\xspace}

\newcommand{\GeV}{\ensuremath{\,\text{GeV}}\xspace}
\newcommand{\TeV}{\ensuremath{\,\text{TeV}}\xspace}

\newcommand{\order}[1]{\ensuremath{\mathcal{O}{\left(#1\right)}}\xspace}

\newcommand{\GF}{\ensuremath{G_\mu}}

\newcommand{\ptsub}[1]{\ensuremath{p_{\text{T},#1}}\xspace}

\renewcommand{\Re}{\mathop{\mathrm{Re}}\nolimits}

\newcommand{\MVOS}{\ensuremath{M_{V}^\text{OS}}\xspace}%
\newcommand{\GVOS}{\ensuremath{\Gamma_{V}^\text{OS}}\xspace}%

\newcommand{\newc}{\newcommand}
\newc{\bi}{\begin{itemize}}
\newc{\ei}{\end{itemize}}
\newc{\benu}{\begin{enumerate}}
\newc{\eenu}{\end{enumerate}}
\newc{\bc}{\begin{center}}
\newc{\ec}{\end{center}}
\newc{\bfig}{\begin{figure}}
\newc{\efig}{\end{figure}}
\newc{\qbar}{\bar{q}}
\newc{\go}{\tilde{g}}
\newc{\PB}{\textsc{Powheg-Box}}

\newcommand{\gammaUPC}{{\sc gamma-UPC}\xspace}

\newcommand{\FeynArts}{{\sc FeynArts}\xspace}
\newcommand{\FormCalc}{{\sc FormCalc}\xspace}

\newcolumntype{.}{D{.}{.}{-1}}
\newcolumntype{d}[1]{D{.}{.}{#1}}

\newcommand{\EW}{\ensuremath{\text{EW}}}

\newcommand{\mr}[1]{\ensuremath{\mathrm{#1}}}
\newcommand{\mc}[1]{\ensuremath{\mathcal{#1}}}
\newcommand{\mbb}[1]{\ensuremath{\mathbb{#1}}}

\colorlet{tableoverheadcolor}{gray!37.5}
\colorlet{tableheadcolor}{gray!25}
\colorlet{tablerowcolor}{gray!12.5}

\def\asymp#1{\;\raisebox{-.4em}{$\widetilde{\scriptstyle #1}$}\;}

\newlength{\width}
\newlength{\height}

\def\draftdate{\relax}
\def\mda{\relax}
\def\mua{\relax}
\def\mla{\relax}
\def\draft{
\def\thtystars{******************************}
\def\sixtystars{\thtystars\thtystars}
\typeout{}
\typeout{\sixtystars**}
\typeout{* Draft mode!
         For final version remove \protect\draft\space in source file *}
\typeout{\sixtystars**}
\typeout{}
\def\draftdate{\today}
\def\mua{\marginpar[\boldmath\hfil$\uparrow$]%
                   {\boldmath$\uparrow$\hfil}\color{black}%
                    \typeout{marginpar: $\uparrow$}\ignorespaces}
\def\mda{\color{red}\marginpar[\boldmath\hfil$\downarrow$]%
                   {\boldmath$\downarrow$\hfil}%
                    \typeout{marginpar: $\downarrow$}\ignorespaces}
\def\mla{\marginpar[\boldmath\hfil$\rightarrow$]%
                   {\boldmath$\leftarrow $\hfil}%
                    \typeout{marginpar: $\leftrightarrow$}\ignorespaces}
\def\Mua{\marginpar[\boldmath\hfil$\Uparrow$]%
                   {\boldmath$\Uparrow$\hfil}\color{black}%
                    \typeout{marginpar: $\uparrow$}\ignorespaces}
\def\Mda{\color{red}\marginpar[\boldmath\hfil$\Downarrow$]%
                   {\boldmath$\Downarrow$\hfil}%
                    \typeout{marginpar: $\downarrow$}\ignorespaces}
\def\Mla{\marginpar[\boldmath\hfil\textcolor{red}{$\Rightarrow$}]%
                   {\boldmath\textcolor{red}{$\Leftarrow $}\hfil}%
                    \typeout{marginpar: $\leftrightarrow$}\ignorespaces}
\overfullrule 5pt
\oddsidemargin 15mm
\marginparwidth 29mm
}

\newcommand{\mhl}{\vphantom{\Big(}}

\newcommand{\Hl}{\vphantom{$\Big($}}

\newcommand{\mwn}{\phantom{0}}
\newcommand{\mwm}{\phantom{-}}

\newcolumntype{C}{>{\centering\arraybackslash}p{0.105\textwidth}}

\newcommand{\spprod}[1]{\left< #1 \right>}
